\documentclass[format=acmsmall,review=false,nonacm]{acmart}
\usepackage{booktabs} 
\usepackage[ruled]{algorithm2e} 
\usepackage{natbib} 

\SetAlFnt{\small}
\SetAlCapFnt{\small}
\SetAlCapNameFnt{\small}
\SetAlCapHSkip{0pt}
\IncMargin{-\parindent}

\setcitestyle{authoryear}

\title{Dynamic Consistent Proportionally Fair Clustering}
\titlenote{This paper appeared in the Proceedings
of the 27th ACM Conference on Economics and Computation (EC~'26)~\cite{micha2026dynamic}.}

\author{Evi Micha}
\affiliation{
  \institution{University of Southern California}
  \city{Los Angeles}
  \country{USA}
}
\email{evi.micha@usc.edu}

\author{Satish Panda}
\affiliation{
  \institution{Indian Institute of Technology Kanpur}
  \city{Kanpur}
  \country{India}
}
\email{satishp21@iitk.ac.in}

\author{Vasilis Varsamis}
\affiliation{
  \institution{University of Southern California}
  \city{Los Angeles}
  \country{USA}
}
\email{varsamis@usc.edu}

\begin{abstract}
Proportional fairness has recently emerged as a compelling notion of fairness in centroid-based clustering, ensuring that every sufficiently large group of agents is adequately represented by the selected centers. While prior work has established strong guarantees in static settings, to the best of our knowledge, the question of how such fairness guarantees can be maintained as the population evolves over time without abrupt changes to the clustering solution has remained unexplored.

In this work, we initiate the study of \emph{dynamic consistent proportionally fair clustering}, where the goal is to maintain an approximately proportionally fair clustering solution under dynamic updates while limiting the number of changes to the set of cluster centers.  We first show that natural dynamic extensions of existing static algorithms fail to guarantee any finite approximation to proportional fairness, even in simple settings, highlighting fundamental challenges in the dynamic regime.

We then present positive results in several dynamic models. In the replacement and incremental settings, we design algorithms that maintain constant-factor approximations to proportional fairness while changing at most two cluster centers per update. For the fully dynamic setting, where agents may both arrive and depart, we introduce a dynamic algorithm that achieves constant-factor proportional fairness with the same update bound, at the cost of a slight relaxation in the group-size threshold required for representation. Our techniques rely on maintaining carefully structured groups of agents entitled to representation and updating centers gradually to preserve stability.
\end{abstract}

\usepackage{xfrac}
\usepackage{cleveref}
\newcommand{\ceil}[1]{\left\lceil #1 \right\rceil}

\newcommand{\G}{\mathcal{G}}

\newcommand{\N}{\bar{N}}
\newcommand{\rnkc}{R_h}
\newcommand{\bnkc}{B_h}

\newtheorem{claim}{Claim}

\newcommand{\gc}{serv}

\newcommand{\ballradius}{r_{ball}}
\newcommand{\ballcenter}{c_{ball}}

\newcommand{\Gr}{\G_{reset}}
\newcommand{\VGC}{\textsc{QualifiedGroupCapture}\xspace}
\newcommand{\RtwoR}{\textsc{Recourse2Replacement}\xspace}

\newcommand{\Initial}{\textsc{InitializationReplacement}\xspace}

\newcommand{\HI}{\textsc{UpdateUnderInsertion}\xspace}

\newcommand{\cfc}{M_{min}}

\newcommand{\GrC}{\textsc{GreedyCapture}\xspace}
\newcommand{\VGU}{\textsc{ValidGroupUpdate}\xspace}
\newcommand{\RtwoDyn}{\textsc{Recourse2Dynamic}\xspace}
\newcommand{\InitialDyn}{\textsc{InitializationDynamic}\xspace}

\usepackage{subcaption}

\usepackage{tikz}
\usetikzlibrary{arrows.meta,positioning}

\usepackage{color-edits}
\usepackage[dvipsnames]{xcolor}

\addauthor[Evi]{em}{red}
\addauthor[Satish]{sp}{blue}
\addauthor[Vasilis]{vv}{green}
\addauthor[Review]{rv}{violet}

\begin{document}

\maketitle
\clearpage

\section{Introduction}
Centroid-based clustering is a well-studied problem in Computer Science and Artificial Intelligence, where, given a set  $N$ of data points, the goal is to select $k$ centers and assign each data point to its closest center. This framework has applications ranging from image segmentation and pattern recognition to data analysis, where the objective is to identify distinct clusters within the data~\cite{shi2000normalized, fortunato2010community, coates2012learning, tan2013data}. In these settings, clustering solutions are typically evaluated using classical objectives such as $k$-center, $k$-median, and $k$-means, which aim to minimize the maximum distance, the sum of distances, and the sum of squared distances, respectively.

There are, however, many applications of clustering that directly affect human beings, such as recommendation systems that group together people with similar preferences and show them similar content~\cite{ungar1998clustering}, civic participation platforms, such as Pol.is, that aim to summarize input from large populations~\cite{SBES+21}, and facility location problems~\cite{liao2008clustering, fotakis2006incremental}, in which clustering is used to decide the placement of shared services or resources. In such applications, it is important to ensure that the resulting clustering solution is fair with respect to the data points, i.e., the agents, rather than being evaluated solely according to classical clustering objectives.  For example, in the case of Pol.is, it is important to ensure that different viewpoints are fairly represented. Similarly, in recommendation systems, unfair clustering may lead to systematic under-exposure of minority interests.

Inspired by these applications, the seminal work of~\cite{chen2019proportionally} reinterpreted centroid-based clustering as a committee selection problem~\cite{faliszewski2017multiwinner}, a line of research that has recently received significant attention in computational social choice~\cite{brandt2016handbook} and aims to ensure that sufficiently large groups of data points or agents are adequately represented.
 Given a set of agents $N$ and a target of $k$ centers, they proposed the notion of \emph{proportional fairness}, requiring that \emph{every group of at least $\sfrac{|N|}{k}$ agents be served (or represented) by at least one center}.  Formally, a clustering is said to be \emph{proportionally fair} if there exists no group of at least $\sfrac{|N|}{k}$ agents and a feasible center such that every member of the group would strictly prefer it to the clustering solution, i.e., each agent is closer to the new center than to any of the existing $k$ centers. This guarantee applies to all sufficiently large groups, without relying on any predefined structure. \citet{chen2019proportionally} show that an approximately proportionally fair clustering solution always exists and can be found in polynomial time, where the approximation is measured by the distance improvement offered by a center outside the current solution to all members of a deviating group.

The introduction of proportional fairness in clustering has inspired a line of follow-up work~\cite{aziz2024proportionall, micha2020proportionally, kellerhals2024proportional, kalayci2024proportional}. To the best of our knowledge, however, all existing results focus on the one-shot setting, where the set of agents is fixed and the goal is to compute a proportionally fair clustering solution once. However, in many real-world applications, the clustering problem is not static; instead, data points may be inserted or deleted over time.
For example, new users may join a recommendation system while others leave, or participants in a civic participation platform may appear or disappear.

In this work, building on recent lines of research on \emph{dynamic clustering}~\cite{cohen2016diameter, lattanzi2017consistent, chan2018fully, henzinger2020fully, henzinger2020dynamic}, our goal is to maintain a clustering solution that remains (approximately) proportionally fair over time as data points are inserted or deleted, while avoiding abrupt changes to the clustering solution.
Limiting the number of changes to the cluster centers over time is important for both computational and practical reasons. From an algorithmic perspective, recomputing a clustering from scratch after every update may be prohibitively expensive. From a practical perspective, ensuring that cluster assignments do not change drastically between consecutive time steps is often crucial, especially in applications involving human participants. For example, in recommendation systems, abrupt changes can degrade personalization and disrupt the user experience~\cite{rana2014extended, chi2007evolutionary}. Similarly, in  platforms like Pol.is, large representational shifts following minor updates may reduce interpretability or erode user trust --- for instance, if the arrival of a single new user were to alter the perceived consensus of the society significantly.

Dynamic clustering algorithms with respect to the classical objectives of $k$-means, $k$-medians and $k$-center have recently received significant attention where the goal is to maintain a desirable clustering while efficiently handling updates to the data~\cite{charikar1997incremental}.  A recent line of work has focused on  dynamic  \emph{consistent} clustering~~\cite{lattanzi2017consistent}. In this setting, an algorithm is said to be \emph{consistent} if, after each update, namely, the arrival, departure, or replacement of a data point, it makes only a small number of changes to its set of $k$ cluster centers. In particular, the number of such updates should be much smaller than the $k$ changes incurred by naively recomputing the clustering after every update. The number of center changes triggered by a single update is known as the \emph{recourse}. The idea of  dynamic consistent clustering was first introduced by~\citet{lattanzi2017consistent}  who focused on how many recourses are necessary when $n$ points are inserted over time to maintain constant approximations with respect to the classical objectives, of  $k$-center, $k$-means and $k$-median.  Recently, ~\citet{lkacki2024fully} extended the idea of consistent dynamic clustering to a fully dynamic setting where an adversary can both delete and insert data points. They show that a constant-factor approximation to the $k$-center objective can be maintained with at most two units of recourse per update, while later~\citet{forster2025dynamic} designed a fully dynamic algorithm that achieves a slightly worse, but still constant-factor, approximation with respect to $k$-center using only one unit of recourse per update.

In this work, we ask analogous questions in the context of proportionally fair clustering by introducing the setting of \emph{dynamic consistent proportionally fair clustering}. Our goal is to maintain a constant-factor approximation to a proportionally fair clustering solution, while ensuring that the solution does not change significantly from one update to the next. We consider three settings: (1) the \emph{replacement} setting, where an adversary can replace an existing data point with a new one; (2) the \emph{incremental} setting, where the adversary can only insert new points; and (3) the \emph{fully dynamic} setting, where the adversary can both insert and delete points.
The main question we aim to answer is the following:

\begin{quote}
\emph{Are there consistent dynamic algorithms that maintain (approximately) proportionally fair clustering solutions with a small number of recourse operations per update?}
\end{quote}

\subsection{Our Contribution. }
A key challenge in maintaining proportionally fair clustering when the number of agents is not constant is that the threshold determining when a group deserves to be represented by a center changes over time. As a result, groups that were previously not eligible for representation may become eligible after the departure of some agents, while groups that were previously eligible may lose their eligibility following the arrival of new agents.

However, even in the replacement setting, where the total number of agents remains constant across rounds,  the problem remains far from trivial. In~\Cref{sec:natural-alg}, we begin by showing that natural algorithms obtained by adapting static approaches can fail dramatically. At a high level, the intuition behind these algorithms is that every group of at least $\sfrac{|N|}{k}$ agents deserves its own center, and therefore, when a new center must be opened, one should remove a center that currently ``serves'' fewer than $\sfrac{|N|}{k}$ agents. In~\Cref{sec:natural-alg}, we show that algorithms that naively follow this intuition fail to provide any constant-factor approximation to proportional fairness.

In~\Cref{sec:replacement}, we study the replacement setting, in which in each round one agent departs and a new agent arrives.  In this model, the proportionality threshold $\lceil \sfrac{|N|}{k}\rceil$ remains fixed over time, since the total number of agents is always equal to $|N|$. We show that, by carefully maintaining groups of agents entitled to representation according to their size and local density, an approximately proportionally fair clustering solution can be maintained with only two units of recourse per update. The key idea is to decompose each replacement into an insertion and a deletion, handling each operation separately.
At a high level, in each round the algorithm maintains a collection of mutually disjoint groups of size at least $\lceil \sfrac{|N|}{k} \rceil$ that are \emph{qualified} for representation. A group is qualified if it is sufficiently large and locally dense, in the sense that no overlapping group of the same size can be enclosed in a ball whose radius is significantly smaller. Each qualified group is assigned a dedicated serving center that lies close to the center of its minimum enclosing ball.
The insertion of a new agent may cause previously qualified groups to lose their qualification, while simultaneously enabling the formation of new qualified groups. In this case, the algorithm updates the collection of groups accordingly and assigns   the closest feasible center to the newly inserted agent  as the serving center of each newly formed group. Symmetrically, the departure of an agent may invalidate some previously qualified groups while allowing previously unqualified groups to become qualified. The algorithm again updates the group structure and assigns  the closest feasible center to the deleted agent  as the serving center of the newly created groups.

In~\Cref{sec:fully-dynamic}, we consider the fully dynamic setting, where agents may both arrive and depart over time.
In this setting, the proportionality threshold is no longer fixed and may vary across rounds, making the problem fundamentally more challenging.
We show that there exists a fully dynamic algorithm with recourse two that maintains a constant-factor approximation to proportional fairness in the incremental setting, and also achieves a constant-factor approximation in the fully dynamic setting when the size of each eligible coalition is allowed to be slightly larger than $\lceil |N(t)|/k \rceil$, where $N(t)$ denotes the set of agents present at round $t$.
At a high level, the algorithm operates in \emph{cycles} of fixed length.
Within each cycle, it enforces proportional fairness with respect to a carefully chosen upper bound on the eligibility threshold.
In the incremental setting, this bound coincides with the true threshold, while in the fully dynamic setting it may exceed the true threshold by only a small additive constant.
By fixing the threshold throughout a cycle, the algorithm avoids reacting to individual deletions, which could otherwise trigger cascading changes to the clustering solution.
At the beginning of each cycle, the algorithm discards all previously maintained groups and recomputes a fresh collection of groups entitled to representation under the fixed threshold.
Insertions are handled eagerly within each cycle, allowing the algorithm to respond promptly when a newly arrived agent forms a sufficiently large and dense group.
Deletions are handled lazily by accumulating them and processing them only at cycle boundaries.

\subsection{Related Work}
Proportionality in centroid clustering was introduced by ~\citet{chen2019proportionally}, 
later revisited by ~\citet{micha2020proportionally}.
This idea of proportional representation was later extended by~\citet{aziz2024proportionall}, who required that any group of size at least $\ell \cdot \sfrac{|N|}{k}$ be represented by at least $\ell$ centers. More broadly, this line of work has sparked a growing body of research on proportionality in  clustering~\cite{kellerhals2024proportional, kalayci2024proportional, li2021approximate,caragiannis2024few, ebadian2024boosting,proportionalNonCentroid2024}.  While these works provide a robust understanding of proportional clustering in static settings, much less is known in dynamic settings, with only a few  exceptions.

The first is the recent work of~\citet{dongmaintaining}, which studies a dynamic clustering setting in which the set of feasible cluster centers evolves over time while the set of agents remains fixed. This distinction makes the problem significantly easier, as the collection of potential coalitions of agents does not change over time. Consequently, it suffices to greedily replace a center whenever a newly feasible center is strictly preferred by a sufficiently large group of agents, without having to account for changing eligibility thresholds or newly emerging coalitions.

The second exception is the work on temporal sortition by~\citet{kalayciMichaTemporal}, which introduces a temporal perspective on proportional representation. Interpreted through the lens of clustering, this work studies sequences of clustering solutions over time and requires that groups receive proportional representation cumulatively across rounds, rather than at every single time step. In particular, groups that are too small to warrant representation in a given round may still be represented over time. Although the techniques in temporal sortition differ substantially from ours, this perspective inspired our use of chained group representations. Intuitively, a group of agents may be considered represented as long as it can be linked to another represented group through a sequence of overlapping balls whose radii decrease geometrically. This idea allows representation guarantees to be maintained across updates without requiring immediate, large-scale changes to the clustering solution.

Consistent dynamic clustering has been studied extensively in recent work for classical objectives such as k-center and k-median ~\cite{lattanzi2017consistent, fichtenberger2021consistent}. It was shown by ~\citet{forster2025dynamic} that for the 
$k$-center objective, a constant-factor approximation is achievable with optimal recourse 
one in incremental, decremental, and fully dynamic models. Although the dynamic model and recourse notions are identical, their techniques do not extend beyond min–max distance objectives, and different algorithmic approaches are required in the presence of proportional representation constraints.

Our work relates to a growing body of literature on social choice in temporal settings, including recent developments in committee selection~\cite{do2022online, bredereck2020electing, bredereck2020votes} and fair division~\cite{elkind2024temporal, cookson2025temporal}. In contrast to this line of work, which focuses on representation guarantees accumulated over time, our goal is to maintain a clustering solution with strong per-round proportional fairness guarantees while incurring only small recourse.


\section{Preliminaries}

We begin by defining the proportionally fair clustering problem in the static setting. We then extend this framework to dynamic settings, where the set of data points evolves over time.

\paragraph{Static Setting.}
Let $(X,d)$ be a metric space, where $d : X \times X \to \mathbb{R}_{\ge 0}$ satisfies symmetry and the triangle inequality. Let $M \subseteq X$ denote the set of feasible cluster centers, and let $N \subseteq X$ be a fixed set of data points. 


 In the $k$-centroid clustering problem, the goal is to choose a set $C \subseteq M$ with $|C| = k$ such that, when each point $i \in N$ is assigned to its closest center in $C$, the resulting clustering optimizes a given objective.  In this work, we aim to ensure that the clustering solution reflects the structure of the data in a balanced and representative manner using the idea of proportional representation. 

\begin{definition}[Proportionally Fair (PF) Clustering]\label{def:PR}
Let $\alpha \ge 1$ and $\gamma \ge 1$.  
A clustering solution $C \subseteq M$ with $|C| = k$ satisfies \emph{$(\gamma,\alpha)$-proportional fairness (PF)} with respect to a threshold $h$ if, for every subset $S \subseteq N$ with $|S| \ge \gamma \cdot h$ and for every $y \in M$, there exists a point $i \in S$ and a center $c \in C$ such that
\[
d(i,c) \le \alpha \cdot d(i,y).
\]
We say that $C$ is \emph{$(\gamma,\alpha)$-PF} if $h = \lceil \sfrac{|N|}{k} \rceil$.
When $\gamma = 1$, we say that the solution is \emph{$\alpha$-PF} (with respect to $h$).
When $\alpha = 1$, we say that the solution is \emph{PF} (with respect to $h$).
\end{definition}

\paragraph{Dynamic Setting.} We consider dynamic clustering settings in which the set of data points evolves over time.  Let $N(t)$ denote the set of data points at time $t$, and let $C(t)$ denote the corresponding set of cluster centers. Throughout the dynamic process, the number of centers $k$ remains fixed, while the data set $N(t)$ may change over time. Consequently, the minimum group size required to be eligible for its own cluster center may vary with $t$. 

Our objective in these dynamic settings is to maintain proportional fairness over time while allowing only limited changes to the set of cluster centers. Specifically, we seek dynamic algorithms that, following each update at time $t$, maintain a set of $k$ centers $C(t)$ that satisfies $(\gamma,\alpha)$-PF with respect to the current data set $N(t)$ and the corresponding group size threshold, $\ceil{\sfrac{|N(t)|}{k}}$, while modifying the existing center set in only a small number of locations.

To formalize the notion of limited change, we utilize the concept of \textit{recourse}.
Given a set of cluster centers $C(t)$, a recourse of size $r$ consists of removing $r$ centers from $C(t)$ and replacing them with $r$ new centers, resulting in a modified center set $C(t+1)$.

We study the following types of updates to the data set.

\paragraph{Replacement Setting. }
In the online replacement setting, at each time step $t$, a data point $i_d(t) \in N(t)$ is adversarially removed and a new data point $i_a(t) \in X$ is adversarially added. The point $i_d(t)$ is said to be replaced by $i_a(t)$, and the update is
$N(t+1) = \bigl(N(t) \setminus \{i_d(t)\}\bigr) \cup \{i_a(t)\}$.
The size of the data set remains constant; that is, $|N(t+1)| = |N(t)|$.

  \paragraph{Incremental Setting.}
In the online incremental setting, at each time step $t$, a data point $i_a(t) \in X$ is adversarially added to the current set of data points. The update is
$N(t+1) = N(t) \cup \{i_a(t)\}$,
and thus the size of the data set increases over time.

\paragraph{Fully Dynamic Setting.}
In the online fully dynamic setting, at each time step $t$, either a data point $i_d(t) \in N(t)$ is adversarially removed or a data point $i_a(t) \in X$ is adversarially added. Accordingly, the update is either
$N(t+1) = N(t) \setminus \{i_d(t)\}$
or
$
N(t+1) = N(t) \cup \{i_a(t)\}$.
The size $|N(t)|$ may increase or decrease over time.

Our goal is to achieve $(\gamma,\alpha)$-PF guarantees for constant $\gamma$ and $\alpha$ in each round together with low recourse per update, even under adversarial sequences of insertions, deletions, or replacements.

We introduce some additional notation that will be useful throughout this work.
For any set $S \subseteq N$, we define the \emph{radius} of $S$, denoted by $\ballradius(S)$, as the minimum radius of a ball centered at a feasible center that contains all points in $S$, i.e., $\ballradius(S) = \min_{y \in M} \max_{i \in S} d(y,i)$ and with a slight abuse of notation, we denote by $\ballcenter(S)$ the center of this ball.
Moreover, for each data point $i \in N$, let $\bnkc(i;N)$ denote a minimum-radius ball centered at a feasible center that contains at least $h$ data points of $N$, including $i$, and let $\rnkc(i;N)$ denote its radius, i.e., $\rnkc(i;N)=\ballradius(\bnkc(i;N))$.
Finally, for each $i \in N$, we denote by $\cfc(i)$ an arbitrary closest feasible center to $i$, i.e., $\cfc(i) \in \arg\min_{y \in M} d(i,y)$.

\section{A Warm-Up: The Problem Is Harder Than It Seems; Natural Approaches Fall Short}\label{sec:natural-alg}

Before moving to our main results, we build intuition for why the problem is more challenging than it might initially appear,  by showing how natural approaches can fail to maintain a constant approximation of PF with only a small number of recourse operations. We describe two natural algorithms obtained by utilizing ideas of the classical \GrC procedure introduced by~\citet{chen2019proportionally} for the static setting and show that the devil is in the details.

We begin by briefly recalling the classical \GrC\ procedure. At a high level, \GrC\ iteratively opens centers in a greedy fashion. In each iteration, balls are grown around all feasible cluster centers at the same rate, and \GrC\ opens a center as soon as it captures at least $\lceil  \sfrac{|N|}{k}  \rceil$ agents; these agents are then disregarded. The algorithm continues to grow balls around the centers that have been opened and disregards any agents captured by them. The procedure terminates once fewer than $\lceil \sfrac{|N|}{k} \rceil$ agents remain.
 This version of  \GrC is known as non-truncated. When balls around open centers stop growing and capturing new points is known as truncated~\cite{kalayci2024proportional, proportionalNonCentroid2024}.

We begin by focusing on the replacement setting, where the threshold for qualifying a center remains fixed and at first glance seems the easier setting.  When a new agent $i_a$ arrives, it may create or enlarge a group of agents whose size now warrants representation by a center under PF. For example, suppose that $\sfrac{|N|}{k} - 1$ agents are co-located, and a new agent arrives at that location. 
This single arrival increases the group size to $\sfrac{|N|}{k}$, crossing the proportional fairness threshold and thereby requiring that the group be represented by a center.
Consequently, any algorithm that aims to maintain a finite approximation to PF must respond by opening a new center close to this group.  This immediately raises the question of which existing center should be closed in order to maintain exactly \(k\) centers.

Suppose that before the arrival of a new agent \(i_a\), we maintain a set of centers \(C\) that satisfies \(\alpha\)-PF for some constant \(\alpha\). Let \(C' = C \cup \{ c^* \}\) where $c^*$ is the center that should be added for the newly created coalition. The challenge is then to decide which center in \(C'\) should be removed in order to restore the budget of \(k\) centers while preserving a constant approximation of PF.

Two natural approaches one might consider are the following.

\paragraph{Least-Supported Center (LSC)}
 Given the temporary set of centers \(C'\), each agent is assigned to its closest center in \(C'\). This induces a partition of the agents and a corresponding notion of \emph{support} for each center, defined as the number of agents assigned to it. The algorithm then removes any center with support less than $\sfrac{|N|}{k}$, retaining the remaining \(k\) centers.

\paragraph{\GrC on Current Centers (GCCC)}
 We run  \GrC (truncated or non-truncated) procedure using \(C'\) as the set of feasible candidate centers. That is, we treat the locations in \(C'\) as the set of possible centers and apply \GrC to select a subset of \(k\) centers among them.

We start by showing that, even in the simple case where agents lie on a line, both algorithms can, over time, produce clustering solutions in the replacement setting that fail to achieve any finite approximation guarantee for PF.

All the missing proofs can be found in~\Cref{app:mising-proofs}. 

\begin{theorem}\label{thm:natural-replacement}
Let $ALG$ be either LSC or (truncated or non-truncated) GCCC. In the replacement setting, there exists an instance for which  $ALG$ does not provide any finite approximation to PF, irrespective of tie breaking.
\end{theorem}

 Notably, this impossibility result holds regardless of how ties are broken; in particular, it is independent of how ties are resolved when multiple balls of equal radius capture sufficiently many points, or when several centers have support less than $\lceil \sfrac{|N|}{k} \rceil$.

Next, we show that the non-truncated GCCC and LSC algorithms also fail to maintain a constant-factor approximation to proportional fairness in the incremental setting. In contrast to the replacement case, however, this impossibility does not hold independently of the tie-breaking rule. We leave it as an open question whether an appropriate tie-breaking strategy can enable either algorithm to achieve a constant-factor approximation to proportional fairness throughout the process, or whether the truncated version of GCCC admits improved guarantees. We conjecture that even the truncated version cannot achieve an approximation better than $\Omega(\log k)$.



\begin{theorem}~\label{thm:natural-insertions-LSC}
Let $ALG$ be LSC or non-truncated GCCC. In the incremental setting, there exists an instance and a tie-breaking rule  such that $ALG$  does not guarantee an approximation to PF better than
$\Omega(k)$.
\end{theorem}


The case in which data points may also be \emph{deleted} is significantly more challenging. The main difficulty is that deletions can decrease the group-size threshold $\ceil{\sfrac{|N|}{k}}$ over time. As a result, groups of individuals that previously did not require representation may suddenly become entitled to representation after a single update. The algorithms above fail to capture this phenomenon.

We illustrate this issue with a simple example. 

\begin{example}

Consider $k \ge 2$ and construct the following instance on the real line. For each $i \in \{1,\dots,k\}$, place two data points at locations $b_i$ and $b_i'$, where $d(b_i,b_i')=1$ and the pairs $(b_i,b_i')$ are mutually far apart, i.e., $d(b_i,b_j) \gg 1$ for all $i \neq j$. Thus, the total number of data points is $n=2k$, and $\ceil{\sfrac{|N|}{k}}=2$.
 Initially, place one cluster center at each location $b_i$. Each pair $\{b_i,b_i'\}$ is therefore represented by a nearby center. Now consider a sequence of deletions in which the points $b_1,b_2,\dots,b_k$ are removed one by one. After the deletion of any single point $b_i$, the remaining point $b_i'$ is still adequately served by the center at $b_i$, and the algorithm is not required to make any changes. However, after the final deletion, all points $b_1,\dots,b_k$ have been removed, and the remaining data set consists of the $k$ points $b_1',\dots,b_k'$. At this point, the group-size threshold becomes $\ceil{\sfrac{|N|}{k}}=1$, and each of the $k$ remaining points forms a valid group that requires representation. Since these points are mutually far apart, restoring proportional representation requires placing a separate center at each of the $k$ locations $b_1',\dots,b_k'$. 
\end{example}

\section{Replacement Setting} \label{sec:replacement}

In this section, we show how to maintain a clustering solution satisfying $O(1)$-PF with only two units of recourse per update in the replacement setting. Throughout the section, we define $h = \lceil \sfrac{|N|}{k} \rceil$ as the threshold determining when a group qualifies for representation by a center; this threshold remains fixed across rounds in the replacement setting.
Before presenting the main ideas, we introduce the following definition, which will play a central role. 
\begin{definition}[Qualification of a Group]
A subset of agents (or \emph{group}) $G \subseteq N$ is said to be \emph{qualified with respect to $N$ and a threshold $h$} if it satisfies the following properties:
\begin{itemize}
    \item \textit{Property 1 (Tightness):} There is no agent $i \in G$ such that $\ballradius(G) > 2 \cdot \rnkc(i;N)$.
    
    \item \textit{Property 2 (Size):} $|G| \ge h$.
\end{itemize}
\end{definition}
Intuitively, this definition identifies groups of agents that are eligible to be assigned a serving center. 
A qualified group must be sufficiently large (with respect to the threshold $h$) to warrant representation, 
and sufficiently tight relative to the local density around each of its members.
Throughout the algorithmic process, every serving center is designated to serve a  qualified group.

Given a collection $\G$ of disjoint qualified groups, an agent is called \emph{assigned} if it belongs to some group $G \in \mathcal{G}$, and \emph{unassigned} otherwise.  A collection $\mathcal{G}$ is called \emph{maximal} with respect to $N$ and $h$ if no additional qualified group can be formed from the unassigned agents; that is, there is no qualified group with respect to $N$  and $h$ contained in $N  \setminus \bigcup_{G \in \mathcal{G}} G$.

 Our dynamic algorithm aims, in each round $t$, to maintain a maximal collection $\mathcal{G}(t)$ of pairwise disjoint groups that are qualified with respect to the current set of agents, denoted by $N(t)$, and the threshold of  $h$ which remains unchanged. The algorithm then assigns a {\em serving center} to each group, denoted $\gc(G)$, which is intended to serve as the center of that group. The goal is to ensure that the serving center assigned to a group is as close as possible to the true center of the group, denoted by $\ballcenter(G)$.

\paragraph{Qualified Group Capture.}
\begin{algorithm}[t]
  \SetAlgoNoLine
  \KwIn{ set of agents $N$, $N' \subseteq N$, threshold $h$}
  \KwOut{A set of groups $\G$.}
  $\G\gets \emptyset$\;
  \While{$|N'|\geq h$}{
    $success \gets TRUE$\;
    Find the  ball with the minimum radius,  denoted by $B^*(N',h)$ that contains $h$ individuals from $N'$
    (break ties arbitrarily)\;
    \For{each $i \in B^*(N',h)$}{
        
      \If{$\ballradius(B^*(N',h)) > 2\cdot \rnkc(i;N)$}{
        $N' \gets N' \setminus \{i\}$\;
        $success \gets FALSE$\;
      
    }
    }
    \If{$success$}{
      $G \gets B^*(N',h)$\;
      $\G\gets \G \cup G$\;
      $N' \gets N' \setminus G$\;
    }
  }
  \caption{\VGC}
  \label{alg:insertion}
\end{algorithm}

Before describing our algorithms in detail, we introduce an algorithm, called \VGC, which serves as a key subroutine for creating sets of disjoint qualified groups with respect to a set of agents $N$ and threshold $h$. Specifically, \VGC  gets as input $N$ and $h$ and a subset $N' \subseteq N$ which indicates the set of agents that can be used for creating qualified groups and works as follows. In each iteration, it identifies a minimum-radius ball in $N'$ that contains at least   $h$ agents, denoted by $B^*(N',h)$.  If the agents in $B^*(N',h)$ do not form a qualified group, then there exists an agent $i \in B^*(N',h)$ with $\rnkc(i;N)$ strictly smaller than half  the radius of $B^*(N',h)$. In this case, all such agents in $B^*(N',h)$ are disregarded from $N'$. Otherwise, the algorithm forms a group consisting of the agents in $B^*(N',h)$ and then disregards them from $N'$. The algorithm repeats this process on the remaining agents in $N'$ until fewer than $h$ agents remain. The following property of this algorithm will become  useful soon.

\begin{lemma}\label{lem:QGC}
When \VGC is called with a set $N$, a subset $N' \subseteq N$, and a threshold $h$, it returns a  collection $\mathcal{G}$ of pairwise disjoint groups, each qualified with respect to $N$ and $h$, such that there is no qualified group contained in $N' \setminus \bigcup_{G \in \mathcal{G}} G$.
\end{lemma}

   \begin{proof}   
    
By definition, every group constructed by \VGC is qualified. Let $U= N' \setminus \bigcup_{G \in \mathcal{G}} G$ be the set of unassigned agents. 
Moreover, upon termination of \VGC, there is no set
$S \subseteq U$ with $|S| \ge h$ that is qualified with respect
to $N$.

To see this, recall that in each iteration \VGC considers a minimum-radius
ball $B^*(N',h)$ containing $h$ agents of the current working
set $N'$.
If the agents in $B^*(N',h)$ form a qualified group with respect to $N$, \VGC
outputs this group and removes it from $N'$.
Otherwise, there exists an agent $i \in B^*(N')$ that violates Property~1 at
radius $\ballradius(B^*(H))$, and \VGC removes all such agents from $N'$.

Since \VGC terminates with less than $h$ data points in $N'$ and $|S|\ge h$, some points in $S$ must have been disregarded from $N'$ at some time. Let $i\in S$ be the first data point from $S$ to be disregarded from $N'$ after some round $t$. 
At that time, $\ballradius(B^*(N'(t-1),h)) < \ballradius(S)$ and since $\ballradius(B^*(N'(t-1)))>2\rnkc(i;N)$ and $i\in B^*(N'(t-1))$, $S$ cannot be a qualified group. 
\end{proof}

\subsection{Description of the Algorithm}\label{subsec:recourse2-insertion}

\begin{algorithm}[t]
  \SetAlgoNoLine
  \KwIn{Set of individuals $N$}
  \KwOut{Collection of groups $\G$,  and set of centers $C$.}

  $C \gets \emptyset$\;
  $\G \gets \VGC(N, N,\ceil{\sfrac{|N|}{k}})$\;

  \For{each $G \in \G$}{
    $\gc(G) \gets \ballcenter(G)$\;
    
    $C \gets C \cup \{\gc(G)\}$\;
  }

  \If{$|C| < k$}{
    Add $k - |C|$ dummy centers to $C$ to ensure $|C| = k$\;
  }

  \caption{\Initial}
  \label{alg:initial}
\end{algorithm}

\begin{algorithm}[t]
  \SetAlgoNoLine
  \KwIn{Groups $\mathcal{G}$, centers $C$, agents $N$, added agent $i_a$,  threshold $h$}
  \KwOut{$\G$, $C$}

  \For{each $G \in \mathcal{G}$}{
    \If{$\exists\, i \in G$ such that $\ballradius(G) > 2 \cdot \rnkc(i; N \cup \{i_a\})$}{
      $\mathcal{G} \gets \mathcal{G} \setminus \{G\}$       \tcp*[r]{Dissolve group $G$} \label{alg:line-r2r-dissolve-1}
    }
  }

  $U \gets (N \cup \{i_a\}) \setminus \bigcup_{G \in \mathcal{G}} G$\;
  $\mathcal{G}' \gets \VGC(N \cup \{i_a\}, U, h)$\;

  \If{$\mathcal{G}' \neq \emptyset$}{
    \For{each $G \in \mathcal{G}'$}{
      $\gc(G) \gets \cfc(i_a)$\;
    }
    $\mathcal{G} \gets \mathcal{G} \cup \mathcal{G}'$\;
    
   $C \gets C \cup \{\cfc(i_a)\}$\;
\If{$|C| = k+1$}{
    Find $c \in C$ such that $c \neq \mathit{serv}(G)$ for every $G \in \mathcal{G}$\;
    $C \gets C \setminus \{c\}$\;
}
  }

  \caption{\HI}
  \label{alg:hi}
\end{algorithm}

\begin{algorithm}[t]
  \SetAlgoNoLine
  \KwIn{Groups $\mathcal{G}$, centers $C$, agents $N$, added agent $i_a$, deleted agent $i_d$, integer $k$.}

  \tcp{\textbf{Initialization}}
  $\G, C \gets $\Initial$(N, N, \ceil{\sfrac{|N|}{k}})$

\For{$t=1,\ldots$}{
\tcp{{$i_a(t)$ is added and $i_d(t)$ is deleted}}

  \tcp{\textbf{Phase 1: handle insertion via Recourse-1}}
  $\G,C\gets \HI(\G,C,N, i_a(t), \ceil{\sfrac{|N|}{k}})$\;

  \BlankLine
  \tcp{\textbf{Phase 2: handle deletion via Recourse-2}}
      \If{$i_d \in G$ for some $G \in \mathcal{G}$}
  { 
    $G \gets G \setminus \{i_d\}$\;
    \If{$|G| < h$}{   
      $\mathcal{G} \gets \mathcal{G} \setminus \{G\}$ \label{alg:line-r2r-dissolve-2}
      \tcp*[r]{Dissolve group $G$}
    }
  }
  $U \gets ((N \cup \{i_a\}) \setminus \{i_d\}) \setminus \bigcup_{G \in \mathcal{G}} G$\;
  $\mathcal{G}' \gets \VGC((N \cup \{i_a\}) \setminus \{i_d\},\ U, \ceil{\sfrac{|N|}{k}})$\;
  \If{$\mathcal{G}' \neq \emptyset$}{
  
      $\forall G\in \G', \gc(G) \gets \cfc(i_d)$\;
    $\mathcal{G} \gets \mathcal{G} \cup \mathcal{G}'$\;

  $C \gets C \cup \{\cfc(i_d)\}$\;
\If{$|C| = k+1$}{
    Find $c \in C$ such that $c \neq \mathit{serv}(G)$ for every $G \in \mathcal{G}$\;
    $C \gets C \setminus \{c\}$\;
}
    }
     $N \gets (N \cup \{i_a\}) \setminus \{i_d\}$\;
  }

  \caption{\RtwoR}
  \label{alg:r2r}
\end{algorithm}


Now, we are ready to describe  the main algorithm of this section, called \RtwoR.

\paragraph{Initialization .}

\RtwoR calls \Initial, which constructs a maximal set  $\mathcal{G}$ of pairwise disjoint qualified groups by running \VGC with inputs the initial set of agents $N$, the whole set $N$ as agents that can be used for grouping and threshold $\ceil{\sfrac{|N|}{k}}$. Then it assigns to each group $G \in \mathcal{G}$ as serving center the actual center of the group, i.e.   $\gc(G)= \ballcenter(G)$. The initial set of centers $C$ then consists of the serving centers to these groups, i.e., $C=\cup_{G\in G} \gc(G)$; if $|C| < k$, additional dummy centers are assigned to ensure that $|C| = k$.

\paragraph{Update under insertion.}
At round $t$, a new agent $i_a(t)$ is inserted. When this occurs, the algorithm invokes algorithm \HI to update the collection of groups $\mathcal{G}$.
Algorithm \HI takes as input the current groups $\mathcal{G}$, centers $C$, agent set $N$, the inserted agent $i_a(t)$, and the threshold $h$.
It dissolves any group in $\mathcal{G}(t-1)$ that becomes unqualified with respect to $N(t-1)\cup\{i_a(t)\}$ because the insertion creates a denser overlapping group, causing the group to violate the local-density condition (Property~1). All agents in such groups are then marked as unassigned.
It then runs \VGC on the resulting set $U$ of unassigned agents (including $i_a(t)$) and adds all returned groups to $\mathcal{G}$.
Each newly formed group is assigned $\cfc(i_a(t))$ as its serving center, i.e., the closest feasible center to the newly inserted point.

\paragraph{Update Under Deletion.} 
In the second phase  the algorithm updates the set of groups $\mathcal{G}$ in response to the deletion of $i_d(t)$ by dissolving groups that are no longer qualified because it no longer satisfies the minimum-size requirement (Property~2). The algorithm then creates new qualified groups  (if they exist) using unassigned agents. Each newly formed group is assigned $\cfc(i_d(t))$ as its serving center i.e., the closest feasible center to the newly deleted point.


\begin{theorem}\label{thm:replacement-2-recourse}
  \RtwoR algorithm maintains a clustering satisfying $20-$PF at all times with a recourse of two per replacement.
     
\end{theorem}

\subsection{Analysis of the Algorithm}
Before we proceed, we introduce some extra  notation.  We  denote by $\mathcal{G}^1(t)$ and $\mathcal{G}^2(t)$ the sets of groups that were created  during the execution of Phase~1 and Phase~2, respectively at round $t$. We also denote by $U(t)$  the set of agents that remain unassigned after the necessary updates following the $t$-th replacement, i.e., $U(t) = N(t) \setminus \bigcup_{G \in \mathcal{G}(t)} G$.

Before proving~\Cref{thm:replacement-2-recourse}, we prove several auxiliary lemmas. We begin by showing that, in each round, the algorithm maintains a set of exactly $k$ cluster centers.

\begin{lemma}\label{lem:r2r-number-of-centers}
Each $C(t)$  has size equal to $k$. 
\end{lemma}
\begin{proof}
By construction, \Initial assigns one center to each group returned by \VGC and then augments the set of centers with dummy centers until $|C(0)| = k$. Hence, $|C(0)| = k$.

Fix some $t$. Assume that $|C(t-1)|=k$. Immediately after an insertion takes place at round $t$, for the first recourse, \VGC runs \HI. We give a brief analysis of \HI. The set of groups $\mathcal{G}(t-1)$ is modified by \HI in phase 1. At this stage, call the set of groups $\mathcal{G}'(t)$. If no new groups are formed, no changes are made to the set of centers. For any newly formed group in $G\in \mathcal{G}'(t)\setminus \mathcal{G}(t-1)$, $\gc(G)=i_a(t)$.

We know $|\mathcal{G}'(t)|\le k$ since each group is a pairwise disjoint subset of $N(t-1)\cup \{i_a(t)\}$ of size $h$ and $|N(t-1)\cup \{i_a(t)\}|\le h\cdot k+1$. Since the number of centers is momentarily $k+1$, by the pigeon-hole principle, there is at least one center $c$ such that $c\ne \gc (G)$ for any $G\in \mathcal{G}'(t)$. Center $c$ is removed from the set of centers to revert to a total of $k$ centers, and we get the set of centers after phase 1. At this stage we call it $C'(t)$
\[
C'(t) \gets \bigl(C(t-1) \cup \{i_a(t)\}\bigr) \setminus \{c\},
\]

Next, we have the deletion of a data point $i_d(t)\in N(t-1)\cup \{i_a(t)\}$. Once again by the same argument, after the set of groups $\mathcal{G}'(t)$ has been modified to $\mathcal{G}(t)$, we know $|\mathcal{G}(t)|\le k$ since each group is a pairwise disjoint subset of $N(t)=N(t-1)\cup \{i_a(t)\}\setminus{i_d(t)}$ of size $h$ and $|N(t)|\le h\cdot k$. If no new groups are formed, no changes are made to the set of centers. For any newly formed group in $G\in \mathcal{G}(t)\setminus \mathcal{G}'(t)$, $\gc(G)=i_d(t)$. Once again, by the pigeon-hole principle, there is at least one center $c$ such that $c\ne \gc (G)$ for any $G\in \mathcal{G}(t)$ which is removed from the set of centers to revert to a total of $k$ centers after Phase~2, 
\[
C(t)\gets \bigl(C'(t) \cup\{i_d(t)\}\bigr) \setminus \{c\}.
\]

\end{proof}

Next, we show that each group in $\G(t)$ is qualified with respect to $N(t)$, while there is no group in $U(t)$ that is qualified with respect to $N(t)$.

\begin{lemma}\label{lem:r2r-qualified-groups}
Each $G\in \G(t)$ is qualified with respect to $N(t)$ and $h$ and there is no $S\subseteq U(t)$ that is qualified with respect to $N(t)$ and $h$. 
\end{lemma}
\begin{proof}
The statement holds for  $\G(0)$ and $U(0)$ due to~\Cref{lem:QGC}.
Now suppose that the statement holds for $\G(t-1)$ and $U(t-1)$.
We show that it also holds for $\G(t)$ and $U(t)$.

We first consider the insertion of the new agent $i_a(t)$.
For every agent $i$, $\rnkc(i;N(t-1))\geq \rnkc(i;N(t-1)\cup \{i_a(t)\})$ as the radius of the smaller ball that captures $h$ agents along with $i_a(t)$ can only decrease when a point is added.

Hence, a group that was qualified at time $t-1$ may cease to be qualified after the
insertion of $i_a(t)$, due to the violation of  Property~1.
On the other hand, Property~2 remains satisfied, as group sizes do not
decrease upon insertion. This is exactly why, in Phase~1, the algorithm identifies and dissolves any groups whose qualified status is compromised by the insertion. The data points in all the dissolved groups and ${i_a(t)}$ are added to $U(t-1)$ to give $U'$. The algorithm then
reconstructs new groups with respect to $N(t-1)\cup \{i_a(t)\}$, by calling \VGC on $U'$.
Due to ~\Cref{lem:QGC}, all groups returned by \VGC are
qualified, and upon termination there are no unassigned agents that could form a
qualified group.

Next consider the deletion of an agent $i_d(t)$.
Deleting a point can only increase $\rnkc(i;N)$ for any datapoint $i$.
Therefore, deletion cannot induce a violation of Property~1 for a
group that was previously qualified.
However, deletion may violate Property~2, since the size of a group may fall
below $h$ if $i_d(t)$ belonged to that group.
This is exactly what Phase~2 checks: if the group containing $i_d(t)$ becomes
too small, it is demolished. Again, the algorithm then calls \VGC on the set of currently unassigned agents. 

Again, due to~\Cref{lem:QGC} all groups returned by \VGC are qualified, and upon termination there
are no unassigned agents that could form a qualified group.
This completes the induction and the proof.

\end{proof}

We next show that the closest feasible center to the agent added at time $t$, i.e, $\cfc(i_a(t))$, serves as a good center for every group that \HI created at this round.

\begin{lemma}\label{lem:r2r-center-G1}
For each $G\in \G^1(t)$, $d(\ballcenter(G), \cfc(i_a(t)) )\leq 8 \cdot\ballradius(G)$. 
\end{lemma}

\begin{proof}

Suppose that $G$ is added to the collection of qualified groups during Phase~1 of round $t$. We begin by showing that $G$ contains an agent that is close to the newly inserted agent. Specifically, we show that there exists $i \in G$ such that
 $d(i, i_a(t))\le 6\cdot \ballradius(G)$.

 Let $U'(t)$ denote the set of unassigned agents immediately before \HI invokes \VGC during Phase~1 of round $t$. Observe that
$U(t-1)\subseteq U'(t)$,
since no new groups have been created yet, while some previously qualified groups may have been dissolved by \HI. Now let $G\subseteq U'(t)$ be a qualified group with respect to $N(t-1)\cup\{i_a(t)\}$.

 
 First, we show that $G$  cannot be a subset of $U(t-1)$. If $G\subseteq U(t-1)$ then we know that $G$ is not qualified with respect to $N(t-1)$. Therefore, there exists an $i\in G$ such that $\ballradius(G)> 2\rnkc(i;N(t-1))$. Since an insertion can only decrease $\rnkc(i;N)$, we have $\rnkc(i;N(t-1))\geq\rnkc(i;N(t-1 )\cup \{i_a\})$. Therefore, $G$ cannot be qualified with respect to $N(t-1)\cup \{i_a\}$.

Therefore,  $G$ should contain either $i_a(t)$ or some $i^*$ that was assigned to a group $G'$ in $\G(t-1)$ which was dissolved during the first \textbf{for} loop of \HI. If $i_a(t)$ is part of $G$ then, indeed  $d(\ballcenter(G), \cfc(i_a(t)) ) \le d(\ballcenter(G), i_a(t) ) + d(i_a(t), \cfc(i_a(t)) )\le 2\cdot \ballradius(G)$. So, we focus on the case where some $i^*\in G$ was assigned to a dissolved group $G' \in \G(t-1)$. First, note that since $G'$ is a qualified group with respect to $N(t-1)$, this means that 
\begin{align*}
   \ballradius(G')/2\leq \rnkc(i^*; N(t-1)). 
\end{align*}

Now, suppose for contradiction that $\ballradius(G)<\ballradius(G')/2$. From the triangle inequality and the fact that $i_a(t) \not\in G$, we get that 
\begin{align*}
    \rnkc(i^*; N(t-1))<\ballradius(G')/2
\end{align*}
which contradicts the inequality above.  Hence we have $\ballradius(G)\geq\ballradius(G')/2$. 

Moreover, notice that since $G'$ is qualified with respect to $N(t-1)$ but not with respect to $N(t-1)\cup \{i_a(t)\}$, there should exist $i\in G'$ such that
$\ballradius(G')/2\leq \rnkc(i; N(t-1))$ and $\ballradius(G')/2> \rnkc(i; N(t-1) \cup \{i_a\})$. This means that $i_a(t)$ is included in the minimum radius ball $\bnkc(i; N(t-1) \cup \{i_a\})$ of at least $h$ agents from $N(t-1) \cup \{i_a\}$ including $i$.  Hence, we get that
\begin{align*}
    d(i,i_a(t)) \leq 2\cdot\rnkc(i; N(t-1) \cup \{i_a\}) < \ballradius(G')\le 2\cdot\ballradius(G) ,
\end{align*}
Consequently, we have that
\begin{align*}
    d(i^*,i_a(t))
    \leq d(i^*,i)+ d(i,i_a(t))
    \leq 2\cdot\ballradius(G')+ 2\cdot\ballradius(G)\leq 6 \cdot\ballradius(G), 
\end{align*}
where the second inequality follows since both $i$ and $i^*$ are part of $G'$. Therefore, 
\begin{align*}
    d(\ballcenter(G),i_a(t))\le d(\ballcenter(G), i^*)+d(i^*, i_a(t))\le 7\cdot \ballradius(G)
\end{align*}
Now, since
    \[d(\cfc(i_a(t)), i_a(t))\le \rnkc(i, N(t-1)\cup\{i_a\})< 1/2 \cdot \ballradius(G')\le \ballradius(G),\]
    by triangle inequality, we get 
    \begin{align*}
    d(\ballcenter(G), \cfc(i_a(t)))
    &\le d(\ballcenter(G), i_a(t))+  d(\cfc(i_a(t)), i_a(t))\\
    &\le 7\cdot\ballradius(G)+\ballradius(G)\\
    &\le 8\cdot \ballradius(G),
     \end{align*}
and the lemma follows. 
\end{proof}

We next establish an analogous guarantee for the groups created during Phase~2 of the $t$-th replacement, by showing that $\cfc(i_d(t))$ is a good center for each newly formed group.

\begin{lemma}\label{lem:r2r-center-G2}
For each $G\in \G^2(t)$, $d(\ballcenter(G), \cfc(i_d(t)) )\leq 7 \cdot\ballradius(G)$
\end{lemma}
\begin{proof}
Suppose that $G$ is added to the collection of qualified groups during Phase~2 of round $t$.

Let $U'$ denote the set of unassigned agents immediately after Phase~1 of round~$t$, and let $U''$ denote the set of unassigned agents immediately before \RtwoR invokes \VGC in Phase~2 of the same round. Since in Phase~1 the algorithm invokes \VGC, and \VGC terminates only when it can no longer construct qualified groups from the unassigned agents, it follows that there are no qualified groups contained in $U'$ with respect to $N(t-1)\cup\{i_a(t)\}$.

Now suppose that $G \subseteq U''$ is a qualified group with respect to $N(t-1)\cup\{i_a(t)\}\setminus\{i_d(t)\}$ that \VGC creates during Phase~2 of the algorithm. We distinguish to two cases.

\paragraph{Case 1: $G\subseteq   U'$. }

First notice that   $G$ is not qualified with respect to $N(t-1)\cup \{i_a(t)\}$ as otherwise \VGC would have created this during its execution in Phase 1. This means that there is $i\in G$ such that $\ballradius(G)/2> \rnkc(i; N(t-1)\cup \{i_a(t)\})$ and $\ballradius(G)/2\leq \rnkc(i; N(t-1)\cup \{i_a(t)\} \setminus \{i_d(t)\})$. From these two inequalities, we can conclude that  $i_d(t)$ is among the data points that participate in the smallest radius ball $\bnkc(i; N(t-1)\cup \{i_a(t)\})$ of at least $h$ data points including $i$ with respect to $N(t-1)\cup \{i_a(t)\}$. Therefore, from the triangle inequality and the fact that $i\in G$, we get that $d(i,i_d(t)) \le 2\cdot\rnkc(i; N(t-1)\cup \{i_a(t)\})< \ballradius(G)$ and $d(\ballcenter(G), i_d(t))\le d(\ballcenter(G),i)+d(i, i_d(t))< 2\cdot\ballradius(G)$.  
Therefore,
 \begin{align*}
    d(\ballcenter(G), \cfc(i_d(t)))\le d(\ballcenter(G), i_d(t))+  d(\cfc(i_d(t)), i_d(t)) &\le2\cdot  d(\ballcenter(G), i_d(t)) \\
  &  \le 4\cdot \ballradius(G).
 \end{align*}

\paragraph{Case 2: $G\not\subseteq U'$. }
This case arises when $G$ contains  agents that became unassigned during Phase 2 of \RtwoR, meaning that a previously qualified group $G'$ was dissolved after the deletion of $i_d(t)$. Let $i^*$ be an agent that was previously assigned to $G'$ and is subsequently assigned to $G$.  Notice since $G'$ is qualified with respect to $N(t-1)\cup \{i_a(t)\}$, and therefore  
 \begin{align*}
    \ballradius(G')/2\leq  \rnkc(i^*; N(t-1)\cup \{i_a(t)\}).
 \end{align*}
 
Now suppose for contradiction that $\ballradius(G)<\ballradius(G')/2$. From the triangle inequality, this would mean that 
\begin{align*}
    \rnkc(i^*; N(t-1)\cup \{i_a(t)\})<\ballradius(G')/2. 
\end{align*}
leading to a contradiction. Hence, $\ballradius(G)\ge \ballradius(G')/2$. 
Thus, we get that
\begin{align*}
    d(i^*,i_d(t))\leq 2\cdot\ballradius(G') \leq 4\cdot\ballradius(G)
\end{align*}
 where the first inequality follows from the  fact  that both $i^*$ and $i_d(t)\in G'$. Further, 
 \begin{align*}
    d(\cfc(i_d(t)), i_d(t))\le \ballradius(G')\leq 2\cdot\ballradius(G)
 \end{align*}
 Since there exists $i^*\in G$ such that $d(i^*, i_d(t))\le 4\cdot \ballradius(G)$, we have that $d(\ballcenter(G), i_d(t))\le 5\cdot\ballradius(G)$ and from triangle inequality we get
    \[
    d(\ballcenter(G), \cfc(i_d(t)))\le d(\ballcenter(G), i_d(t))+  d(\cfc(i_d(t)), i_d(t))\le 7\cdot \ballradius(G).
    \]
    
\end{proof}

From the above two lemmas, we get, 
\begin{lemma} \label{lem:r2r-feasibleCenter-all-groups}
For each $G\in \G(t)$, there exists $c \in C(t)$ such that, $d(\ballcenter(G), c) \leq 8 \cdot\ballradius(G)$.
\end{lemma}

\begin{proof}
Fix a time step $t$ and a group $G \in \G(t)$. We consider three cases,
depending on when $G$ was created.

\paragraph{Case 1: $G \in \G^1(t)$.}
By~\Cref{lem:r2r-center-G1}, 
$d(\ballcenter(G), \cfc(i_a(t))) \leq 8 \cdot\ballradius(G)$.
Moreover, by construction of \RtwoR (Phase~1), every group in $\G^1(t)$ is
assigned center $\gc(G)= \cfc(i_a(t))$, and this center is included in $C(t)$.

\paragraph{Case 2: $G \in \G^2(t)$.}
By \Cref{lem:r2r-center-G2}, there exists an agent $i \in G$ such that
$d(\ballcenter(G), \cfc(i_d(t))) \leq 7 \cdot\ballradius(G)$
By construction of \RtwoR (Phase~2), every group in $\G^2(t)$ is assigned
center $\gc(G)= \cfc(i_d(t))$, and this center is included in $C(t)$.
 
\paragraph{Case 3: $G \in \G(t)\setminus(\G^1(t)\cup \G^2(t))$.}
Then $G$ is a group that existed prior to the $t$-th replacement and was not
dissolved in either phase, so it remains in $\G(t)$.
In particular, its assigned center $\gc(G)$ is not replaced, since \RtwoR
only updates the set of centers by removing a center that is not assigned to
any group in the current collection $\G$.
Hence, $\gc(G)\in C(t)$.

If $G$ was created during the initialization phase, then by construction
$\gc(G)\in G$, and the claim holds trivially.
Otherwise, $G$ was created during Phase~1 or Phase~2 of some earlier iteration, in which case the claim follows directly from Lemmas~\ref{lem:r2r-center-G1} and~\ref{lem:r2r-center-G2} as above.

\end{proof}

We then show the following lemma. 
\begin{lemma}\label{lem:r2both-approximation}
Let $C$ be a clustering solution with $|C| \le k$, and let $\mathcal{G}$ be a maximal set of pairwise disjoint groups that are qualified with respect to $N$ and group size $h$. For any $\alpha\geq 1$, if for every group $G \in \mathcal{G}$, there exists a center $c \in C$  such that $d(\ballcenter(G),c) \le \alpha \cdot\ballradius(G)$, then $C$ satisfies $(2\alpha+4)-PF$ with respect to $N$ for group size $h$.
\end{lemma}

\begin{proof}
 We distinguish into three cases. 
    
    \paragraph{Case 1: $S\in \mathcal{G}$.}
    In this case, the claim follows directly.
    \paragraph{Case 2:  $S\nsubseteq U$.}
    In this case, there exists an agent $i \in S$ that is assigned to some group $G \in \mathcal{G}$. Therefore, we have $\rnkc(i;N)\le \ballradius(S)$, which implies that $2\cdot\ballradius(S)\ge \ballradius(G)$, since $G$ is qualified. Select the center  $c\in C$, $d(\ballcenter(G),c)\le \alpha\cdot \ballradius(G)$. Then we have, 
    \[d(\ballcenter(S), c)\le d(\ballcenter(S), i)+ d(i,\ballcenter(G))+ d(\ballcenter(G), c) \]
    \[\implies d(\ballcenter(S), c)\le \ballradius(S)+\ballradius(G)+ \alpha\cdot\ballradius(G)\le (2\alpha+3)\cdot\ballradius(S)  \]

    \paragraph{Case 3: $S\subseteq U$.}
    Since $S$ is unqualified, there is some $i_0\in S$ such that $\rnkc(i_0;N)< \ballradius(S)/2$. Consider $\bnkc(i_0;N)$. If $\bnkc(i_0;N)\subseteq U$, then there is some $i_1\in \bnkc(i_0;N)$ such that $\rnkc(i_1;N)< \rnkc(i_0;N)/2$. If $\bnkc(i_1;N)\subseteq U$ then there is some $i_2\in \bnkc(i_1;N)$ such that $\rnkc(i_2;N)< \rnkc(i_1;N)/2$ and so on, which forms a chain which eventually ends at some index $j$ such that $\bnkc(i_j;N)\nsubseteq U$. Thus, there is some $G\in \mathcal{G}$ and $i\in G$ such that $i\in \bnkc(i_j; N)$. Since $G$ is qualified, $\rnkc(i_j;N)\ge \ballradius(G)/2$. Since $\rnkc(i_j;N)< \ballradius(S)/2$, we have $\ballradius(G)<\ballradius(S)$. Let for $c\in C$, $d(\ballcenter(G),c)\le \alpha\cdot \ballradius(G)$. Then we have,
    \[
    d(\ballcenter(S),c)\le d(\ballcenter(S),i_0)+2\cdot\sum_{l=0}^{j}\Bigl(\rnkc(i_l;N)\Bigr) +d(i,\ballcenter(G))+d(\ballcenter(G), c)
    \]
    \[
    \implies d(\ballcenter(S),c)\le \ballradius(S)+\ballradius(S)\cdot\sum_{l=0}^{\infty}\Bigl(1/2^{l}\Bigr) +  \ballradius(G)+\alpha\cdot \ballradius(G)
    \]
    \[
    \implies d(\ballcenter(S),c)\le \ballradius(S)+2\cdot \ballradius(S) + (\alpha+1)\cdot \ballradius(G)\le (\alpha+4)\cdot \ballradius(S)
    \]

    Now fix any $y\in M$ and let $r=\max_{i\in S}d(i,y)$, so that
$\ballradius(S)\le r$. In Case 2, the same triangle inequality
starting at $y$ gives $d(y,c)\le r+(2\alpha+2)\ballradius(S)$,
since $d(y,i)\le r$. In Case 3, starting at $y$ gives
$d(y,c)\le r+(\alpha+3)\ballradius(S)$, since $d(y,i_0)\le r$.
Case 1 is covered by Case 2. Thus, as $\alpha\ge 1$, in every case
$d(y,c)\le (2\alpha+3)r$. Choose $i'\in S$ with $d(i',y)=r$.
Then $d(i',c)\le d(i',y)+d(y,c)\le(2\alpha+4)d(i',y)$,
as required.

\end{proof}

\begin{proof}[Proof of~\Cref{thm:replacement-2-recourse}]
The theorem directly follows by 
\Cref{lem:r2r-number-of-centers}, \Cref{lem:r2r-qualified-groups}, \Cref{lem:r2r-feasibleCenter-all-groups} and \Cref{lem:r2both-approximation}.
\end{proof}

\section{Fully Dynamic Setting}\label{sec:fully-dynamic}

\begin{algorithm}[t]

  \SetAlgoNoLine
  \KwIn{agents $\N$,  collection of  groups $\G$, set of centers $C$, insertion $i_a$, group size $h$, integer $k$.}
  \KwOut{collection of valid groups $\G$, and set of centers $C$.}
    $\N\gets \N\cup \{i_a\}$\;
    $I\gets 0$\;
    
    \For{$G\in \G$}{
        \If{$G\cap \bnkc(i_a;\N)\ne \emptyset$}{
        $I\gets I\cup \{G\}$ \tcp*[r]{Collect groups that intersect with $\bnkc(i_a;\N)$}
        }
    }

    \tcp{There is at least one group intersecting with $\bnkc(i_a,\N)$}
    \If{$I\ne\emptyset$} 
    {

        $G^*\gets \arg\min_{G\in I}\ballradius(G)$   \tcp*[r]{Check the group with the smallest radius}
        \If{$\ballradius(G^*)>2\cdot\rnkc(i_a;\N) $}{
            $\G\gets(\G\cup \{\bnkc(i_a;\N)\})\setminus I$\;   
            $\gc(\bnkc(i_a;\N))\gets \ballcenter(\bnkc(i_a;\N))$\; 
            $C\gets C\cup\{\gc(\bnkc(i_a;\N))\}$\;
        }
        \Else{
            \If{$\gc(G^*)\ne \ballcenter(G^*)$}{
                $C\gets C\cup\{\ballcenter(G^*)\}$\; $\gc(G^*)\gets \ballcenter(G^*)$\;
            }
        }
    }
   \tcp{$\bnkc(i_a,\N)$ does not overlap with any group}
    \Else{
        $\G\gets\G\cup \{\bnkc(i_a;\N)\}$\;
        $\gc(\bnkc(i_a;\N))\gets \ballcenter(\bnkc(i_a;\N))$\;
        $C\gets C\cup\{\gc(\bnkc(i_a;\N))\}$\; 
    }
    \If{$|C|=k+1$}{
        Find $c\in C$ such that $\nexists G\in \G$ with $\gc(G)=c$\;
        $C\gets C\setminus\{c\}$
    }

  \caption{\VGU}
  \label{alg:VGU}
\end{algorithm}

\begin{algorithm}[t]
  \SetAlgoNoLine
  \KwIn{agents $N$, integer $k$.}
  \KwOut{collection of groups $\G$,  and set of centers $C$.}

  $C \gets \emptyset$\;
  $\G \gets \GrC(N, \ceil{\sfrac{|N|}{k}})$\;

  \For{each $G \in \G$}{
    $\gc(G) \gets \ballcenter(G)$\;
    $C \gets C \cup \{\gc(G)\}$\;
  }

  \If{$|C| < k$}{
    Add $k - |C|$ dummy centers to $C$ to ensure $|C| = k$\;
  }

  \caption{\InitialDyn}
  \label{alg:initialDyn}
\end{algorithm}

\begin{algorithm}[t]

  \SetAlgoNoLine
  \KwIn{Groups $\mathcal{G}$, centers $C$, agents $N$,  integer $k$.}

\tcp{\textbf{Initialization}}
$\G, C \gets $\InitialDyn$(N,k)$
$\bar{N} \gets N$, $D \gets \emptyset$\;
\tcp{Incremental setting only: let $h_0=\lceil |N|/k\rceil$ and
process the first $kh_0-|N|$ insertions using \textrm{\VGU} at threshold
$h_0$ before starting the loop.}

\For{$t=1,\ldots$}{

 \tcp{\textbf{Start new cycle every $k$ rounds}}
   \If{$(t\bmod k)=1$ }{
        $N\gets \N\setminus D$\tcp*[r]{Update $N$ by deleting points in $D$ from working set $\N$}
        $\N\gets N$ ; $D\gets \emptyset$ \tcp*[r]{Reset $\N$ and $D$}
        $h\gets \ceil{\sfrac{(|N|+k)}{k}}$ \tcp*[r]{Update  $h$}

        $\G \gets \GrC(N, h)$\tcp*[r]{Create groups from scratch}
        \For{$G\in \G$}{
             $\gc(G)\gets \arg \min_{c  \in C} d(c,\ballcenter(G))$\;
         }
         $\Gr\gets \G $
   
    }

  \tcp{\textbf{Phase 1: handle insertion/deletion via Recourse-1}}

    \If{$\text{a data point $i_a$ is inserted}$}{
        $\G,C \gets \VGU(\N, \G, C,i_a, h, k)$ \tcp*[r]{Update groups and centers}
    }
    \Else{
        $D\gets D\cup \{i_d\}$ \tcp*[r]{If a point is deleted, it is included in the buffer $D$}
    }

  \BlankLine
  \tcp{\textbf{Phase 2: handle threshold effects via Recourse-2}}

  \If{$\Gr \cap \G\neq \emptyset$}{
    $G\gets$ arbitrary group in $\Gr \cap \G$\;
    

        $\gc(G) \gets \ballcenter(G)$\;
    $C \gets C \cup \{\gc(G)\}$\;
    \If{$|C| = k+1$}{
        Find $c \in C$ such that $c \neq \gc(H)$ for every $H \in \G$\;
        $C \gets C \setminus \{c\}$\;
    }
    $\Gr \gets \Gr \setminus \{G\}$\;

    }

}
 
  \caption{\RtwoDyn}
  \label{alg:RtwoDyn}
\end{algorithm}

In this section, we present a recourse two  algorithm for both the incremental and fully dynamic settings. We show that there exists a dynamic algorithm with recourse two, denoted $\RtwoDyn$, that maintains an $O(1)$-PF solution  in the incremental setting, and a \linebreak $\bigl(1 + \sfrac{3k}{|N|},\, O(1)\bigr)$-PF, solution in the fully dynamic setting.

As in the replacement setting, $\RtwoDyn$ maintains, at every round $t$, a maximal collection of pairwise disjoint groups entitled to representation under a threshold $h$, denoted by $\G(t)$.  We say that a group is \emph{eligible} to receive a center if its size is at least $h$. However, while the high-level objective remains the same, the algorithmic techniques required in the incremental and fully dynamic settings differ substantially from those used in the replacement setting.

\paragraph{Key Differences from the Replacement Setting.}

In the replacement setting, $\RtwoR$ explicitly maintains a set of qualified groups satisfying the properties described earlier. The first recourse operation is used to handle local changes triggered by the insertion of a new agent, while the second recourse operation is used to handle local changes triggered by the deletion of an agent.

In contrast, $\RtwoDyn$ adopts a fundamentally different strategy.
Instead of maintaining and updating a collection of qualified groups over time, the algorithm periodically recomputes a fresh set of groups by invoking  $\GrC$~\cite{chen2019proportionally}.
Recall that $\GrC$ constructs groups of size $h$ using a ball-growing process.

While $\RtwoDyn$ still uses its first recourse operation to handle local changes with respect to the maintained groups due to insertions --- still differently than $\RtwoR$ --- it employs the second recourse in a qualitatively different manner. Specifically, the second recourse is no longer tied to local changes caused by deletions, but instead is used to accommodate global changes in the threshold that indicate the eligibility of a group  to get a center.

Note that when the threshold $h(t)$ changes, the set of groups eligible for a center may change entirely. A single threshold update can cause many --- potentially all --- groups previously constructed by $\GrC$ to become ineligible simultaneously. This violation is global rather than local, as it affects multiple groups at once and therefore cannot be handled by localized techniques.




\subsection{Description of the Algorithm}

$\RtwoDyn$ starts by calling $\GrC$ on the initial agent set $N(0)$ with threshold $\lceil \sfrac{N(0)}{k} \rceil$. The initial set of centers consists of the centers of all groups returned by $\GrC$, together with dummy centers if necessary to ensure that $|C(0)| = k$.

\paragraph{Cycles and Thresholds.}
The execution of $\RtwoDyn$ is divided into \emph{cycles}, each consisting of $k$ consecutive rounds and each starting at some $t' \equiv 1 \pmod{k}$~\footnote{As noted in \RtwoDyn{}, in the incremental setting we use \VGU{} to
process insertions until the population size is a multiple of~$k$.
The next insertion is round~1 of the first regular cycle.}. Consider an arbitrary cycle that spans rounds
$t',\, t'+1,\, \ldots,\, t'+k-1$.
At the beginning of the cycle, the algorithm fixes the threshold
$h=\left\lceil\frac{|N(t'-1)|+k}{k}\right\rceil$.
The algorithm maintains this threshold throughout the cycle. Although deletions may decrease the true proportionality threshold $\lceil |N(t)|/k \rceil$ during a round $t\in[t',t'+k-1]$, it is never recomputed. Note that
$\left\lceil\sfrac{|N(t)|}{k}\right\rceil \le h$
for every round $t$ in the cycle. Thus, $h$ remains an upper bound on the true eligibility threshold throughout the cycle.


\paragraph{Recomputing Groups at the Start of a Cycle.}
At the beginning of each cycle, $\RtwoDyn$ discards all previously maintained groups in $\G(t'-1)$ and recomputes a fresh collection of groups by running $\GrC$ on the current agent set $N(t'-1)$ using threshold
$h=\left\lceil\frac{|N(t'-1)|+k}{k}\right\rceil$.
Let $\Gr$ denote the resulting collection of groups, where each group $G\in\Gr$ has size at least $h$.
The collection $\Gr$ replaces the previously maintained groups and serves as the collection of disjoint groups maintained throughout the current cycle.
For each group, the algorithm aims to ensure that a center close to its true center is included in the clustering solution.
Ideally, each group $G\in\Gr$ would immediately be assigned its true center $\ballcenter(G)$.
However, this could require up to $k$ center replacements at once, violating the recourse constraint.
Instead, the algorithm performs these replacements gradually over the course of the cycle, as described below.

\paragraph{Gradual Center Replacement.}

Rather than updating all centers simultaneously, $\RtwoDyn$ gradually transitions to the new clustering solution over the course of the cycle. At the beginning of the cycle, each group $G\in\Gr$ is assigned as a temporary serving center, denoted as $\gc(G)$, the center from the current clustering solution closest to $\ballcenter(G)$. As we show later, this suffices to preserve an $O(1)$ approximation to proportional fairness. During the cycle, these temporary centers are replaced one by one by the corresponding true centers $\ballcenter(G)$. Since at most one such replacement is performed in each round, the recourse remains bounded. Furthermore, a temporary center can be removed only after its corresponding true center has been introduced, ensuring that the approximation guarantee is maintained throughout the transition.

\paragraph{Handling Insertions and Deletions Within a Cycle.}
Even though agents may both arrive and depart over time, $\RtwoDyn$ handles insertions and deletions asymmetrically within each cycle. Deletions are processed lazily: when an agent is deleted, it is simply added to a buffer $D$ and no immediate changes are made to the maintained groups. In contrast, insertions are handled eagerly by immediately adding the new agent to the working set $\bar N(t)$, which consists of the agents present at the beginning of the cycle together with all agents inserted since then. Formally, let $A(t)$ and $D(t)$ denote the sets of agents inserted and deleted, respectively, from the beginning of the current cycle up to and including round~$t$. Then, for every $t\in[t',t'+k-1]$,
$\bar N(t)=N(t'-1)\cup A(t)$.

\paragraph{Handling Insertions Within a Cycle.}
We now describe how the algorithm processes insertions. Throughout this section, let $\beta\geq 1$ be a fixed parameter of the algorithm, whose value will be chosen later to optimize the approximation factor.
Let $i_a(t)$ be an agent inserted at round $t$. The algorithm considers the candidate group $\bnkc(i_a(t); \N(t))$, which recall is defined as the minimum-radius ball that captures $h$ agents from the current working set $\N(t)$ including $i_a(t)$.

If the candidate group does not overlap any maintained group in $\G(t-1)$ (or $\Gr$ if $t=t'$), the algorithm creates the group and immediately adds its true center to the clustering solution.

If the candidate group overlaps with existing groups, the algorithm compares its radius to the radii of the overlapping groups. If the candidate group has radius less than $\sfrac{1}{\beta}$ times the radius of every overlapping group, the overlapping groups are dissolved and replaced by the candidate group, whose true center is immediately added to the clustering solution. Otherwise, the maintained groups remain unchanged. In this case, the algorithm immediately replaces the temporary center of the minimum-radius group overlapping with $\bnkc(i_a(t);\N(t))$ by its true center.

\paragraph{Handling Deletions Within a Cycle.}
Deletions are handled lazily. When an agent is deleted during a cycle, it is added to a set $D$ of deleted agents. No groups are dissolved and no centers are updated in response to deletions during the cycle. 
At the start of each new cycle, the algorithm refreshes the agent set by removing all accumulated deletions, i.e., $N \leftarrow \N \setminus D$, and resets $\N\gets N$ and $D \leftarrow \emptyset$.

\begin{theorem}[Dynamic Proportionally Fair Clustering]\label{thm:recourse-2-dynamic}
    \RtwoDyn algorithm maintains a clustering with $k$ centers with a recourse of two per update that satisfies $(1,18)-$PF with respect to the incremental setting and $(1+\sfrac{3}{\ceil{\sfrac{|N|}{k}}},18)$-PF with respect to the fully dynamic setting. 
\end{theorem}

\subsection{Analysis of the Algorithm}

We focus on an arbitrary cycle occurring over rounds $[t',\, t'+k-1]$, where $(t' \bmod k) = 1$. We will show that for every round in this cycle, i.e.,  $t \in [t',\, t'+k-1]$, the conditions of \Cref{thm:recourse-2-dynamic} are satisfied.

We start by showing that \RtwoDyn maintains $k$ centers in each round. 
\begin{lemma}\label{lem:full-num-centers}
    \RtwoDyn maintains exactly $k$ centers at all times. 
\end{lemma}
\begin{proof}
    Fix a round $t$. Assume that $|C(t-1)|=k$. \RtwoDyn ensures that groups $G\in \G(t)$ are disjoint and  for each $G$ we have $|G|\ge h$, where $h= \ceil{(|N(t'-1)|+k)/k}$. Recall that $\N$ is reset to $N(t'-1)$ just before the first update.
    
    Since a cycle is for $k$ updates, $|\N(t)|$ can never exceed $|N(t'-1)|+k$. Moreover, since for each group in $G\in \G(t)$ we have $G\subseteq \N(t) $ and groups in $\G(t)$ are pairwise disjoint, we can have at most $k$ groups. For any insertion, \RtwoDyn calls \VGU in Phase~1. If \VGU opens a new center, $|C|$ is momentarily $k+1$, then by the pigeon-hole principle, since $|\G(t)|\le k$, there is a center $c\in C$ such that for all $G\in \G(t)$, $\gc(G)\ne c$. Thus, \VGU
    removes $c$ and $C$ reverts to $k$ centers.

    Similarly, in Phase~2, \RtwoDyn iterates through the groups in  $\Gr$ calculated at the beginning of the cycle, and if some $G\in \Gr \cap \G(t)$ is found such that its actual center, $\ballcenter(G)$, is not in $C$, then \RtwoDyn sets $\gc(G)= \ballcenter(G)$ and allocates $\ballcenter(G)$ at $C$. Once again $|C|=k+1$ momentarily. By pigeon hole principle \RtwoDyn finds a center $c\in C$ such that for all $G\in \G(t)$, $\gc(G)\ne c$. This $c$ is removed and we get $C(t)$ where $|C(t)|=k$.
\end{proof}

We next establish a collection of technical lemmas.

\begin{lemma}\label{lem:greedy-capture}
    If \GrC is run for a set of data points $N$ and group size $h$ and returns a set of groups $\G$, then for any $S\subseteq N$, with $|S|\ge h$,  and any $y\in M$, there exists $G\in\G$ such that $d(\ballcenter(G),y)\le 2\cdot\max_{i\in S}d(i,y)$ and $\ballradius(G)\le \max_{i\in S}d(i,y)$. 
\end{lemma}

\begin{proof}
\GrC smoothly increases  $\delta$. Given any $S\subseteq N,\ |S|\ge h$ and $y\in M$, let $r = \max_{i \in S}d(i,y)$. Then, at least some $p\in S$ gets captured when $\delta = \delta_1\le r$ by  the center of some group $G\in \G$, that had already captured at least $h$ data points by the time the parameter $\delta= \delta_1$, since $|G|\ge h$. Thus, $\ballradius(G)\le \delta_1\le r$ and $d(\ballcenter(G),y)\le d(p, \ballcenter(G))+d(p,y)\le2\cdot r$, and the claim follows.
\end{proof}

The next two lemmas show that, for every group created at some round $t''\in[t',t]$, either its true center is included in $C(t)$, or there exists another center sufficiently close to it.

\begin{lemma}\label{lem:fully-center-new-group}
   For every  $G\in \G(t)\setminus \Gr$,  it holds that  $\ballcenter(G)\in C(t)$.  
\end{lemma}
\begin{proof}
        Whenever a new group $G$ is included in $\G$, at the same time, \RtwoDyn includes $\ballcenter(G)$ in $C$ and allocates $\gc(G)= \ballcenter(G)$. Since only those centers $c\in C$ such that $c\ne \gc(G')$ for any $G'\in \G$ are removed, as long as $G$ continues to be in $\G$, we have $\ballcenter(G)\in C$.
\end{proof}

\begin{lemma}\label{lem:fully-center-all-groups}
Let $t''\in [t',t)$. For every $G\in \G(t'')$ or $G\in \Gr$ such that  $G\not\in \G(t)$, there exists $G'\in \G(t)$ such that $d(\ballcenter(G),\ballcenter(G'))< \Big(1+2/(\beta-1)\Big)\cdot \ballradius(G)$ and  $\ballcenter(G')\in C(t)$. 
\end{lemma}
\begin{proof}
    Observe that a group $G\in \G(t'')$ may be removed at some round $t_1\in (t'',t]$, or a group $G\in \Gr$ may be removed at some round $t_1\in [t',t]$ after an insertion update only if the smallest ball $\bnkc(i_a(t_1);\N(t_1))$ that captures $h$ agents from $\N(t_1)$ including $i_a(t_1)$ intersects with $G$, and has a significantly smaller radius relative to $\ballradius(G)$, i.e., $\ballradius(G)> \beta \cdot \rnkc(i_a(t_1); \N(t_1))$. The algorithm removes all the intersected groups from $\G$ and replaces them with a new group $G_1=\bnkc(i_a(t_1);\N(t_1))$. At the same time, \RtwoDyn includes $\ballcenter(G_1)$ in $C$ and allocates $\gc(G_1)= \ballcenter(G_1)$.

    The group $G_1$ itself may later be removed by the same mechanism. That is, there may exist a later round $t_2 \in (t_1, t]$ at which $G_1$ is removed due to intersection with another group $G_2 = \bnkc(i_a(t_2), \N(t_2))$ whose radius is smaller by a factor of at least $\beta$. Continuing this process, we obtain a sequence of groups
\[
G_1, G_2, \dots, G_{j^*},
\]
where $G_{j^*} \in \mathcal{G}(t)$ is the final surviving group in this chain, and $\ballcenter(G_{j^*}) \in C(t)$.

We now bound the distance between the centers of $G$ and $G_{j^*}$. Since $G$ intersects $G_1$, we have
\[
d(\ballcenter(G), \ballcenter(G_1)) \le \ballradius(G) + \ballradius(G_1).
\]
Similarly, for each $j \ge 1$, the intersection of $G_j$ and $G_{j+1}$ implies
\[
d(\ballcenter(G_j), \ballcenter(G_{j+1})) \le \ballradius(G_j) + \ballradius(G_{j+1}).
\]
Applying the triangle inequality along the chain yields
\[
d(\ballcenter(G), \ballcenter(G_{j^*}))
\le \ballradius(G) + 2\sum_{j=1}^{j^*-1} \ballradius(G_j)+\ballradius(G_{j^*}).
\]

By construction, the radii decrease geometrically: $\ballradius(G_j) < \ballradius(G)/\beta^{j}$. Substituting this bound gives
\[
d(\ballcenter(G),\ballcenter(G_j^*))
< \ballradius(G)\left(1 + 2\sum_{k=1}^{\infty} \frac{1}{\beta^{k}}\right)
= \ballradius(G)\left(1 + \frac{2}{\beta - 1}\right).
\]

Since $G_{j^*} \in \mathcal{G}(t)$ and $G_{j^*} \notin \Gr$, by \cref{lem:fully-center-new-group} we have $\ballcenter(G_{j^*}) \in C(t)$ and the claim follows.
\end{proof}

Next, we show that for every agent inserted at some round $t''\in [t',t]$, there exists a center that is close to the center of the ball with the smallest radius that captures $i_a(t'')$ together with  $h-1$ other agents from the working agent set $\N(t'')$, i.e., $\rnkc(i_a(t''); \N(t''))$.

\begin{lemma}\label{lem:fully-inserted-Center} 
  If $i_a(t'')$ is the inserted agent at some round $t''\in [t',t]$, then there exists $ c\in C(t)$ such that  $d(i_a(t''), c)\le \Bigl(4+2\beta+2/(\beta-1)\Bigr)\cdot \rnkc(i_a(t''); \N(t''))$. 
\end{lemma}
\begin{proof}
    When $i_a(t'')$ is inserted at time $t''$, \RtwoDyn calls \VGU, which checks if $\bnkc(i_a(t''); \N(t''))$ intersects any group $G\in \G(t''-1)$ if $t''\ge t'+1$ (or $\Gr$ if $t''= t'$). If not, $\bnkc(i_a(t''); \N(t'')$ is included to get $\G(t'')$. The same results if $\bnkc(i_a(t''); \N(t'')$ has a significantly smaller radius relative to every $G\in \G(t''-1)$ (or $G\in \Gr$ if $t''= t'$) that it intersects, i.e., for all $G$ such that $\bnkc(i_a(t''); \N(t''))\cap G\ne \emptyset$, $\ballradius(G)>\beta\cdot \rnkc(i_a(t'');\N(t''))$. $\ballcenter(\bnkc(i_a(t''); \N(t''))$ immediately gets included in $C$ for the above two scenarios. Then the statement follows either by~\Cref{lem:fully-center-new-group} or by ~\Cref{lem:fully-center-all-groups}. 
    
    Third, if $\bnkc(i_a(t''); \N(t''))$ intersects some already existing groups, but for $G^*\in \G(t''-1)$ (or $G^*\in \Gr$ if $t''= t'$) such that $G^*\cap \bnkc(i_a(t''); \N(t''))\ne \emptyset$, and $G^*$ has the smallest radius among the intersecting groups, if $\ballradius(G^*)\le \beta\cdot \rnkc(i_a(t''); \N(t''))$, then, \VGU immediately ensures that $\ballcenter(G^*)$ gets included in $C(t'')$ if not already, and the set of valid groups remains unchanged, i.e. $\G(t'')=\G(t''-1)$. 

    Thus by triangle inequality, we have $G^*\in \G(t'')$ such that 
    \[d(i_a(t''), \ballcenter(G^*))\le 2\cdot\rnkc(i_a(t''); \N(t''))+\ballradius(G^*)\]

    $G^*$ is either eventually removed from $\G$ or continues to survive in which case $\ballcenter(G^*)\in C(t)$. In the former case, by \Cref{lem:fully-center-all-groups}, we have for all times, a center $c\in C(t)$ such that 

    \begin{align*}
        d(\ballcenter(G^*),c) &\le (1+2/(\beta-1))\cdot \ballradius(G^*)\\
        \implies  d(i_a(t''),c) & \leq  2\cdot\rnkc(i_a(t'');\N(t'')))+\ballradius(G^*) + (1+2/(\beta-1))\cdot \ballradius(G^*) \\
        \implies d(i_a(t''),c) & \le \big(2+2\beta +2\beta/(\beta-1)\big)\cdot \rnkc(i_a(t'');\N(t'')) \\
        \implies d(i_a(t''),c) & \le \big(4+2\beta +2/(\beta-1)\big)\cdot \rnkc(i_a(t'');\N(t'')))
    \end{align*}
   and the lemma follows. 
\end{proof}

Next we show that at the end of the  cycle the solution is  approximate PF with respect to $N(t'+k-1)$ and $h$ which indicates the resetting nature of the algorithm every $k$ steps.  
\begin{lemma}\label{lem:Reset}
$C(t'+k-1)$ satisfies $\Bigl( 6+2\beta+2/(\beta-1)\Bigr)-$PF for $N(t'+k-1)$ and threshold $h$.
\end{lemma}
\begin{proof}
    We will show that $C(t'+k-1)$ satisfies the claim of the statement with respect to $\N(t'+k-1)=N(t'-1)\cup A(t'+k-1)$. Then, the statement holds by the following claim and the fact that $N(t'+k-1)=N(t'-1)\cup A(t'+k-1) \setminus D(t'+k-1)$.

        \begin{claim}
            If a clustering solution $C$ satisfies $\gamma$-PF with respect to $N$ and threshold $h$, then it also satisfies  $\gamma$-PF with respect to any $N'\subseteq N$ and threshold $h$.
        \end{claim}\label{lem:PF-subset-N}
        
        \begin{proof}
        Consider any subset $S \subseteq N'$ with $|S| \ge h$. 
        
        Since $C$ satisfies $\gamma$-PF with respect to $N$ and $h$, and $N'\subseteq N$ there exists a center $c \in C$ and a point $x \in S$ such that
        \[
        d(x,c) \le \gamma \cdot \ballradius(S).
        \]
        Therefore, $C$ satisfies $\gamma$-PF with respect to $N'$ and threshold $h$.
        \end{proof}

    Note that for every $G\in \Gr$ and $G\in \G(t'+k-1)$, $\ballcenter(G)\in C(t'+k-1)$, since \RtwoDyn has replaced for every $G\in \Gr$,   $\gc(G)$ with $\ballcenter(G)$. Moreover, by \Cref{lem:fully-center-new-group}, the same is true for $G\in \G( t'+k-1)\setminus \Gr$. 

    Consider any $S\subseteq N(t'-1)$ and $y\in M$, then by \Cref{lem:greedy-capture}, we have $G\in \Gr$ such that $d(y,\ballcenter(G))\le 2\cdot r$, where $r=\max_{i\in S}d(i,y)$ is the maximum distance  of $y$ from points in $S$, and $r\ge \ballradius(G)$. Either $G\in \G(t'+k-1)$ and therefore by~\Cref{lem:fully-center-new-group} $\ballcenter(G)\in C(t'+k-1)$, or  by \Cref{lem:fully-center-all-groups} if $G\notin \G(t'+k-1)$, then $\exists c\in C(t'+k-1)$, such that $d(\ballcenter(G),c)\le (1+2/(\beta-1)\big)\cdot \ballradius(G)$. Then by triangle inequality, 
    \[d(y, c)\le r+\ballradius(G)+(1+2/(\beta-1)\big)\cdot \ballradius(G)\le (3+2/(\beta-1)\big)\cdot r\]

    In the second case, if $S\nsubseteq N(t'-1)$, then among points in $S$, if $i_a(t'')$ is the last data point to be introduced, as the insertion in round $t''$, then from \Cref{lem:fully-inserted-Center}, we have $\exists c\in C(t)$ such that
    \[d(i_a(t''),c)\le (4+2\beta+2/(\beta-1))\cdot \rnkc(i_a(t''); \N(t''))\]
    
    Since $S\subseteq \N(t'')$ and $i_a(t'')\in S$, we have $r\ge \ballradius(\bnkc(i_a(t''); \N(t'')))$. Then by triangle inequality we have
    \[d(y,c)\le d(y,i_a(t''))+d(i_a(t''),c)\le (5+2\beta+2/(\beta-1))\cdot r\]  

    Since in the worst case $d(y,c)\le (5+2\beta+2/(\beta-1))\cdot r$, the claim that $C(t'+k-1)$ satisfies $(6+2\beta+2/(\beta-1))-$PF with respect to $N(t'+k-1)$ for threshold $h$ follows.

\end{proof}

Now, let $h_{\mathrm{old}}$ denote the threshold fixed at the beginning of the previous cycle. We show that if, at the end of the previous cycle, the clustering solution was approximately PF with respect to $h_{\mathrm{old}}$, then it remains approximately PF up to round $t$ with respect to the agents present at the beginning of the current cycle and the threshold $\max\{h, h_{\mathrm{old}}\}$.

\begin{lemma}\label{lem:Old-Data-PF}
    $C(t)$ satisfies $(12+2\beta+2/(\beta-1))-$PF with respect to $N(t'-1)$ and threshold $\max\{h,h_{old}\}$.  

\end{lemma}

\begin{proof} 

    By~\Cref{lem:Reset}, if the threshold of the previous cycle was $h_{old}$, then $C(t'-1)$ satisfies $\beta_1= (6+2\beta+2/(\beta-1))-$PF with respect to $N(t'-1)$ and threshold $h_{old}$. Immediately before the round $t'$, \RtwoDyn calculates $\Gr$ which is the updated groups that \GrC returns with respect to the threshold $h=\ceil{\sfrac{(|N(t')|+k)}{k}}$.
    
    Now, consider any $S\subseteq N(t'-1)$, $|S|\ge \max\{h,h_{old}\}$ and any $y\in M$. Let $r= \max_{i\in S}d(i,y)$. By \Cref{lem:greedy-capture}, there exists $ G\in \Gr$ such that $d(y,\ballcenter(G))\le 2\cdot r$ and $\ballradius(G)\le r$.
    For each $G\in \Gr$, there are three possibilities:
    
    \paragraph{Case I: $G\not\in \G(t)$. }
    Then, from \Cref{lem:fully-center-all-groups} there is $G'\in \G(t)$  such that $d(\ballcenter(G),\ballcenter(G'))\le \Big(1+2/(\beta-1)\Big)\cdot \ballradius(G)$ and  $\ballcenter(G')\in C(t)$.  Therefore,
    \begin{align*}
        d(y,\ballcenter(G')) &\le d(y,\ballcenter(G))+d(\ballcenter(G),\ballcenter(G')) \\
        \implies d(y,\ballcenter(G'))&\le 2\cdot r+(1+2/(\beta-1))\cdot \ballradius(G)\le (3+2/(\beta-1))\cdot r
    \end{align*}
    implying $(4+2/(\beta-1))-PF$.

    \paragraph{Case II: $G\in \G(t)$ and $\ballcenter(G)\in C(t)$.} Then, we have $\ballcenter(G)\in C(t)$ and $d(y,\ballcenter(G))\le 2\cdot r$ implying $3-PF$. 
    
    \paragraph{Case III: $G\in \G(t)$ and $\ballcenter(G)\not \in C(t)$. }
    Since $C(t'-1)$ satisfies $\beta_1-$PF with respect to $N(t'-1)$, we have some center $c'\in C(t'-1)$ such that $d(y, c')\le (\beta_1+1)\cdot r$. Since $\gc(G)= \arg\min_{c\in C(t'-1)}d(\ballcenter (G), c)$, 
    \begin{align*}
        d(\ballcenter(G), \gc(G))&\le d(\ballcenter(G),c')\le d(\ballcenter(G), y)+d(y,c')\\
        \implies d(\ballcenter(G), \gc(G))&\le 2\cdot r+ (\beta_1+1)\cdot r \le (3+\beta_1)\cdot r\\
        \implies d(y, \gc(G))&\le d(y, \ballcenter(G))+d(\ballcenter(G),\gc(G))\le (5+\beta_1)\cdot r
    \end{align*}

    implying in the worst case, $(6+\beta_1)$ or $(12+2\beta+2/(\beta-1))-$PF and the lemma follows.

\end{proof}

Now, from the previous two lemmas, we can show the following main lemma. 
\begin{lemma}\label{lem:fully-Combined-PF}
    $C(t)$ satisfies $\Bigl( 12+2\beta+2/(\beta-1)\Bigr)-$PF with respect to $N(t)$ and group size $\max\{h,h_{old}\}$.
\end{lemma}
\begin{proof}

    Consider any $S\subseteq N(t)$, $|S|\ge \max\{h,h_{old}\}$ and $y\in M$. Let $r= \max_{i\in S} d(i,y)$. We make a distinction between two kinds of $S$. 
    
    If $S\subseteq N(t'-1)$, then by \Cref{lem:Old-Data-PF}, the statement follows. 

   If $S\nsubseteq N(t'-1)$. Among data points in $S$, let $i_a(t'')$ be the most recently introduced data point. Then $S\subseteq N(t'')$ implying $S\subseteq \N(t'')$. Therefore, $r\ge \ballradius(\bnkc(i_a(t'');N(t'')))$. By~\Cref{lem:fully-inserted-Center} and triangle inequality, we have $c\in C(t)$ such that
   \begin{align*}
       d(i_a(t''),c) &\le (4+2\beta+2/(\beta-1))\cdot \ballradius(\bnkc(i_a(t'');\N(t'')))\le (4+2\beta+2/(\beta-1))\cdot r\\
       \implies d(y,c)&\le d(y, i_a(t''))+d(i_a(t''),c)\le (5+2\beta+2/(\beta-1))\cdot r
   \end{align*}
    Since in the worst case $d(y,c)\le (11+2\beta +2/(\beta-1))\cdot r$, the lemma follows.
\end{proof}

    We are now ready to prove the main theorem for dynamic clustering.
\begin{proof}[Proof of \cref{thm:recourse-2-dynamic}]
    Let $h$ and $h_{old}$ denote the group size thresholds for the current and previous cycles respectively. By \Cref{lem:fully-Combined-PF}, we have $C(t)$ satisfies $(12+2\beta+2/(\beta-1))-$PF with respect to $N(t)$ for threshold $\max\{h,h_{old}\}$. Setting \(\beta=2\) gives an approximation factor of \(18\).

Second, we have $h_{old}= \ceil{(|N(t'-k-1)|+k)/k}$, and $h= \ceil{(|N(t'-1)|+k)/k}$. In the
incremental setting, we have $\max\{h, h_{old}\}=h$ and for $t\in [t',t'+k-1]$,
$\ceil{|N(t)|/k}=h$ and the theorem follows. Since a cycle has $k$ rounds, we have
$|N(t'-k-1)|\le |N(t'-1)|+k$ implying $h_{old}\le h+1$ in the fully dynamic setting. Therefore,
$\max\{h, h_{old}\}\le h+1$. Moreover, we have $|N(t'-1)|\le |N(t)|+k$ for $t\in [t',t'+k-1]$,
implying $h\le\ceil{|N(t)|/k}+2$. Therefore, we have $\max\{h, h_{old}\}\le h+1\le
\ceil{|N(t)|/k}+3$ and the theorem follows.

It remains to handle the incremental setting when the initial population
size $n_0 = |N(0)|$ is not a multiple of $k$. Let
$h_0 = \lceil n_0/k \rceil$. Starting from the groups and centers
returned by initialization, we apply \VGU{} at threshold $h_0$ for the
first $kh_0 - n_0$ insertions. The true threshold remains $h_0$
throughout this initial phase. Since every initial group starts with
its true center, the argument of Lemma~\ref{lem:Reset} gives $12$-PF after each
of these insertions, with at most one unit of recourse per insertion.
At the end of this phase, the population size is $kh_0$, a multiple
of $k$, so the regular cycles begin with the next insertion and the
preceding analysis applies.

\end{proof}

\section{Complexity of the Algorithms}
The computational bottleneck of our algorithms is the repeated computation of minimum-radius balls containing at least $h$ agents. Specifically, \VGC\ and \GrC repeatedly compute such balls, while the qualification tests require computing balls of the form $B_h(i;N)$. All remaining operations, including updating the maintained groups and assigning serving centers, require only polynomial time. When the set of feasible centers $M$ is finite with $|M|=m$, each ball computation can be performed in polynomial time by checking every feasible center. Hence, all of our algorithms run in polynomial time in $n$ and $m$ per update. When every point in the metric space is feasible, these computations reduce to the \emph{minimum enclosing ball with outliers} problem~\cite{shenmaier2013problem}, which admits a PTAS in Euclidean space. Using this PTAS preserves polynomial running time while increasing the approximation factor by an arbitrarily small constant. For arbitrary metric spaces in which every point is feasible, we initialize
$M=N(0)$ and augment $M$ whenever an agent appears at a new location.
At each round, if the current solution satisfies $(\gamma,\alpha)$-PF
with respect to $M$, then it satisfies $(\gamma,2\alpha)$-PF over the
entire metric space, with the same sequence of centers and hence the
same recourse. To see this, consider any eligible coalition $S$ and
any center $y$ in the metric space. Let $p$ be the location of an
agent in $S$ closest to $y$. Then, for every $i\in S$,
\(
    d(i,p) \le d(i,y)+d(y,p) \le 2d(i,y).
\)
Since $p\in N$, the $(\gamma,\alpha)$-PF guarantee for $N$ gives some
$i\in S$ and selected center $c$ such that
$d(i,c)\le\alpha d(i,p)\le 2\alpha d(i,y)$. Thus the same solution
satisfies $(\gamma,2\alpha)$-PF over the entire metric space.

\section{Conclusion}

Our results raise several directions for future work. First, it is natural to ask whether similar guarantees can be obtained with \emph{recourse one} per update. Recourse-one algorithms are known to be optimal for a number of classical clustering objectives, but proportional fairness imposes additional combinatorial structure; determining whether recourse one suffices (or proving a matching lower bound) would sharpen our understanding of the trade-off between stability and fairness. 
 Second, the fully dynamic setting remains largely open. Specifically, can one maintain a \((1,O(1))\)-PF clustering solution --- i.e., preserving the eligibility threshold exactly --- while using only constant recourse per update? Our constructions suggest that deletions create an intrinsic challenge for preserving proportional fairness, but it is unclear whether this obstacle is fundamental or an artifact of current algorithms. 
Finally, another interesting direction is to extend our framework to richer notions of proportional representation, such as the definition introduced by~\citet{aziz2024proportionall}, which requires that every group of size at least $\ell \cdot \sfrac{|N|}{k}$ be represented by $\ell$ cluster centers, rather than by a single center.

\section*{Generative AI Usage}  
We used generative AI tools to revise text, check proofs and help draft parts of some proofs. The authors verified all content and take full responsibility for it.

\bibliographystyle{ACM-Reference-Format}
\bibliography{abb, sample-bibliography}

\newpage
\appendix

\section{Missing Proofs}~\label{app:mising-proofs}
\subsection*{Proof of~\Cref{thm:natural-replacement}}

\begin{proof}

\begin{figure}[t]
\centering

\begin{subfigure}[t]{0.48\textwidth}
\centering
\begin{tikzpicture}[scale=0.55]
\useasboundingbox (-5,-3) rectangle (5,1);
\draw[thick] (-5,0) -- (5,0);
\fill[blue] (-3,0) circle (3pt);
\node[below] at (-3,0) {$-x$};
\fill[blue] (4,0) circle (3pt);
\node[below] at (4,0) {$1+x$};
\fill[blue] (-1,0) circle (3pt);
\node[below] at (-1,0) {$-1$};
\fill[blue] (1,0) circle (3pt);
\node[below] at (1,0) {$1$};
\fill[red] (-3-0.1,0.5) rectangle +(0.2,0.2);
\fill[red] (4-0.1,0.5) rectangle +(0.2,0.2);
\fill[yellow] (0,0) circle (2pt);
\node[above] at (0,0) {O};
\draw[thick] (-5,-2) -- (5,-2);
\fill[blue] (-3,-2) circle (3pt);
\node[below] at (-3,-2) {$-y$};
\fill[blue] (4,-2) circle (3pt);
\node[below] at (4,-2) {$1+y$};
\fill[blue] (-1,-2) circle (3pt);
\node[below] at (-1,-2) {$-1$};
\fill[blue] (1,-2) circle (3pt);
\node[below] at (1,-2) {$1$};
\fill[red] (-3-0.1,-2+0.5) rectangle +(0.2,0.2);
\fill[red] (4-0.1,-2+0.5) rectangle +(0.2,0.2);
\fill[yellow] (0,-2) circle (2pt);
\node[above] at (0,-2) {O};
\end{tikzpicture}
\caption{Initial configuration.}
\label{fig:initial}
\end{subfigure}
\hfill
\begin{subfigure}[t]{0.48\textwidth}
\centering
\begin{tikzpicture}[scale=0.55]
\useasboundingbox (-5,-3) rectangle (5,1);
\draw[thick] (-5,0) -- (5,0);
\node[below] at (-3,0) {$-x$};
\fill[blue] (-5,0) circle (3pt);
\fill[blue] (-5,0.25) circle (3pt);
\node[below] at (-5,0) {$-2-x$};
\fill[blue] (4,0) circle (3pt);
\node[below] at (4,0) {$1+x$};
\fill[blue] (-1,0) circle (3pt);
\node[below] at (-1,0) {$-1$};
\fill[blue] (1,0) circle (3pt);
\node[below] at (1,0) {$1$};
\fill[red] (-3-0.1,0.5) rectangle +(0.2,0.2);
\fill[red] (-5-0.1,0.5) rectangle +(0.2,0.2);
\fill[red] (4-0.1,0.5) rectangle +(0.2,0.2);
\fill[yellow] (0,0) circle (2pt);
\node[above] at (0,0) {O};
\draw[thick] (-5,-2) -- (5,-2);
\node[below] at (-3,-2) {$-y$};
\fill[blue] (4,-2) circle (3pt);
\node[below] at (4,-2) {$1+y$};
\fill[blue] (-1,-2) circle (3pt);
\node[below] at (-1,-2) {$-1$};
\fill[blue] (1,-2) circle (3pt);
\node[below] at (1,-2) {$1$};
\fill[red] (-3-0.1,-2+0.5) rectangle +(0.2,0.2);
\fill[red] (4-0.1,-2+0.5) rectangle +(0.2,0.2);
\fill[yellow] (0,-2) circle (2pt);
\node[above] at (0,-2) {O};
\end{tikzpicture}
\caption{Adversarial action 1: agents leave $-x$ and $-y$ and relocate to $-2-x$, opening a new center there.}
\label{fig:A1}
\end{subfigure}

\vspace{0.5cm}

\begin{subfigure}[t]{0.48\textwidth}
\centering
\begin{tikzpicture}[scale=0.55]
\useasboundingbox (-5,-3) rectangle (5,1);
\draw[thick] (-5,0) -- (5,0);
\fill[blue] (-5,0) circle (3pt);
\fill[blue] (-5,0.25) circle (3pt);
\node[below] at (-5,0) {$-2-x$};
\fill[blue] (4,0) circle (3pt);
\node[below] at (4,0) {$1+x$};
\fill[blue] (-1,0) circle (3pt);
\node[below] at (-1,0) {$-1$};
\fill[blue] (1,0) circle (3pt);
\node[below] at (1,0) {$1$};
\fill[red] (-3-0.1,0.5) rectangle +(0.2,0.2);
\node[below] at (-3,0) {$-x$};
\fill[red] (-5-0.1,0.5) rectangle +(0.2,0.2);
\fill[red] (4-0.1,0.5) rectangle +(0.2,0.2);
\fill[yellow] (0,0) circle (2pt);
\node[above] at (0,0) {O};
\draw[thick] (-5,-2) -- (5,-2);
\fill[blue] (4,-2) circle (3pt);
\node[below] at (4,-2) {$1+y$};
\fill[blue] (-1,-2) circle (3pt);
\node[below] at (-1,-2) {$-1$};
\fill[blue] (1,-2) circle (3pt);
\node[below] at (1,-2) {$1$};
\fill[red] (4-0.1,-2+0.5) rectangle +(0.2,0.2);
\fill[yellow] (0,-2) circle (2pt);
\node[above] at (0,-2) {O};
\end{tikzpicture}
\caption{State 1: the center at $-y$ has been discarded.}
\label{fig:S1}
\end{subfigure}
\hfill
\begin{subfigure}[t]{0.48\textwidth}
\centering
\begin{tikzpicture}[scale=0.55]
\useasboundingbox (-5,-3) rectangle (5,1);
\draw[thick] (-5,0) -- (5,0);
\fill[blue] (4,0) circle (3pt);
\node[below] at (4,0) {$1+x$};
\fill[blue] (-1,0) circle (3pt);
\node[below] at (-1,0) {$-1$};
\fill[blue] (1,0) circle (3pt);
\node[below] at (1,0) {$1$};
\fill[yellow] (0,0) circle (2pt);
\node[above] at (0,0) {O};
\fill[red] (-3-0.1,0.5) rectangle +(0.2,0.2);
\node[below] at (-3,0) {$-x$};
\fill[red] (-5-0.1,0.5) rectangle +(0.2,0.2);
\node[below] at (-5,0) {$-2-x$};
\fill[red] (4-0.1,0.5) rectangle +(0.2,0.2);
\draw[thick] (-5,-2) -- (5,-2);
\fill[blue] (-5,-2) circle (3pt);
\fill[blue] (-5,-2+0.25) circle (3pt);
\fill[blue] (4,-2) circle (3pt);
\fill[blue] (-1,-2) circle (3pt);
\node[below] at (-1,-2) {$-1$};
\fill[blue] (1,-2) circle (3pt);
\node[below] at (1,-2) {$1$};
\fill[yellow] (0,-2) circle (2pt);
\node[above] at (0,-2) {O};
\fill[red] (-5-0.1,-2+0.5) rectangle +(0.2,0.2);
\node[below] at (-5,-2) {$-2-y$};
\fill[red] (4-0.1,-2+0.5) rectangle +(0.2,0.2);
\node[below] at (4,-2) {$1+y$};
\end{tikzpicture}
\caption{Adversarial action 2: the two agents at $-2-x$ relocate to $-2-y$, opening a new center there. The configuration momentarily has $5$ centers.}
\label{fig:A2}
\end{subfigure}

\vspace{0.5cm}

\begin{subfigure}[t]{0.48\textwidth}
\centering
\begin{tikzpicture}[scale=0.55]
\useasboundingbox (-5,-3) rectangle (5,1);
\draw[thick] (-5,0) -- (5,0);
\fill[blue] (4,0) circle (3pt);
\node[below] at (4,0) {$1+x$};
\fill[blue] (-1,0) circle (3pt);
\node[below] at (-1,0) {$-1$};
\fill[blue] (1,0) circle (3pt);
\node[below] at (1,0) {$1$};
\fill[yellow] (0,0) circle (2pt);
\node[above] at (0,0) {O};
\fill[red] (-3-0.1,0.5) rectangle +(0.2,0.2);
\node[below] at (-3,0) {$-x$};
\fill[red] (4-0.1,0.5) rectangle +(0.2,0.2);
\draw[thick] (-5,-2) -- (5,-2);
\fill[blue] (-5,-2) circle (3pt);
\fill[blue] (-5,-2+0.25) circle (3pt);
\fill[blue] (4,-2) circle (3pt);
\fill[blue] (-1,-2) circle (3pt);
\node[below] at (-1,-2) {$-1$};
\fill[blue] (1,-2) circle (3pt);
\node[below] at (1,-2) {$1$};
\fill[yellow] (0,-2) circle (2pt);
\node[above] at (0,-2) {O};
\fill[red] (-5-0.1,-2+0.5) rectangle +(0.2,0.2);
\node[below] at (-5,-2) {$-2-y$};
\fill[red] (4-0.1,-2+0.5) rectangle +(0.2,0.2);
\node[below] at (4,-2) {$1+y$};
\end{tikzpicture}
\caption{State 2 (second case): the center at $-2-x$ is discarded, leaving $4$ centers.}
\label{fig:S2}
\end{subfigure}
\hfill
\begin{subfigure}[t]{0.48\textwidth}
\centering
\begin{tikzpicture}[scale=0.55]
\useasboundingbox (-5,-3) rectangle (5,1);
\draw[thick] (-5,0) -- (5,0);
\fill[blue] (4,0) circle (3pt);
\node[below] at (4,0) {$1+x$};
\fill[blue] (-1,0) circle (3pt);
\node[below] at (-1,0) {$-1$};
\fill[blue] (1,0) circle (3pt);
\node[below] at (1,0) {$1$};
\fill[blue] (-3,0) circle (3pt);
\node[below] at (-3,0) {$-x$};
\fill[yellow] (0,0) circle (2pt);
\node[above] at (0,0) {O};
\fill[red] (-3-0.1,0.5) rectangle +(0.2,0.2);
\fill[red] (4-0.1,0.5) rectangle +(0.2,0.2);
\draw[thick] (-5,-2) -- (5,-2);
\fill[blue] (-5,-2) circle (3pt);
\fill[blue] (4,-2) circle (3pt);
\node[below] at (4,-2) {$1+y$};
\fill[blue] (-1,-2) circle (3pt);
\node[below] at (-1,-2) {$-1$};
\fill[blue] (1,-2) circle (3pt);
\node[below] at (1,-2) {$1$};
\fill[yellow] (0,-2) circle (2pt);
\node[above] at (0,-2) {O};
\fill[red] (-5-0.1,-2+0.5) rectangle +(0.2,0.2);
\node[below] at (-5,-2) {$-2-y$};
\fill[red] (4-0.1,-2+0.5) rectangle +(0.2,0.2);
\end{tikzpicture}
\caption{Rebalancing move: the adversary returns one of the two agents at $(-(2+y),1)$ to $(-x,0)$, restoring an arrangement isomorphic to the initial configuration with $x'=x$, $y'=y+1$.}
\label{fig:S3}
\end{subfigure}

\caption{The adversarial replacement sequence used in the proof of Theorem~3.1. The top line is Line 0 and the bottom line is Line 1. Blue circles denote agents and red squares denote centers.}
\label{fig:warmup}
\end{figure}
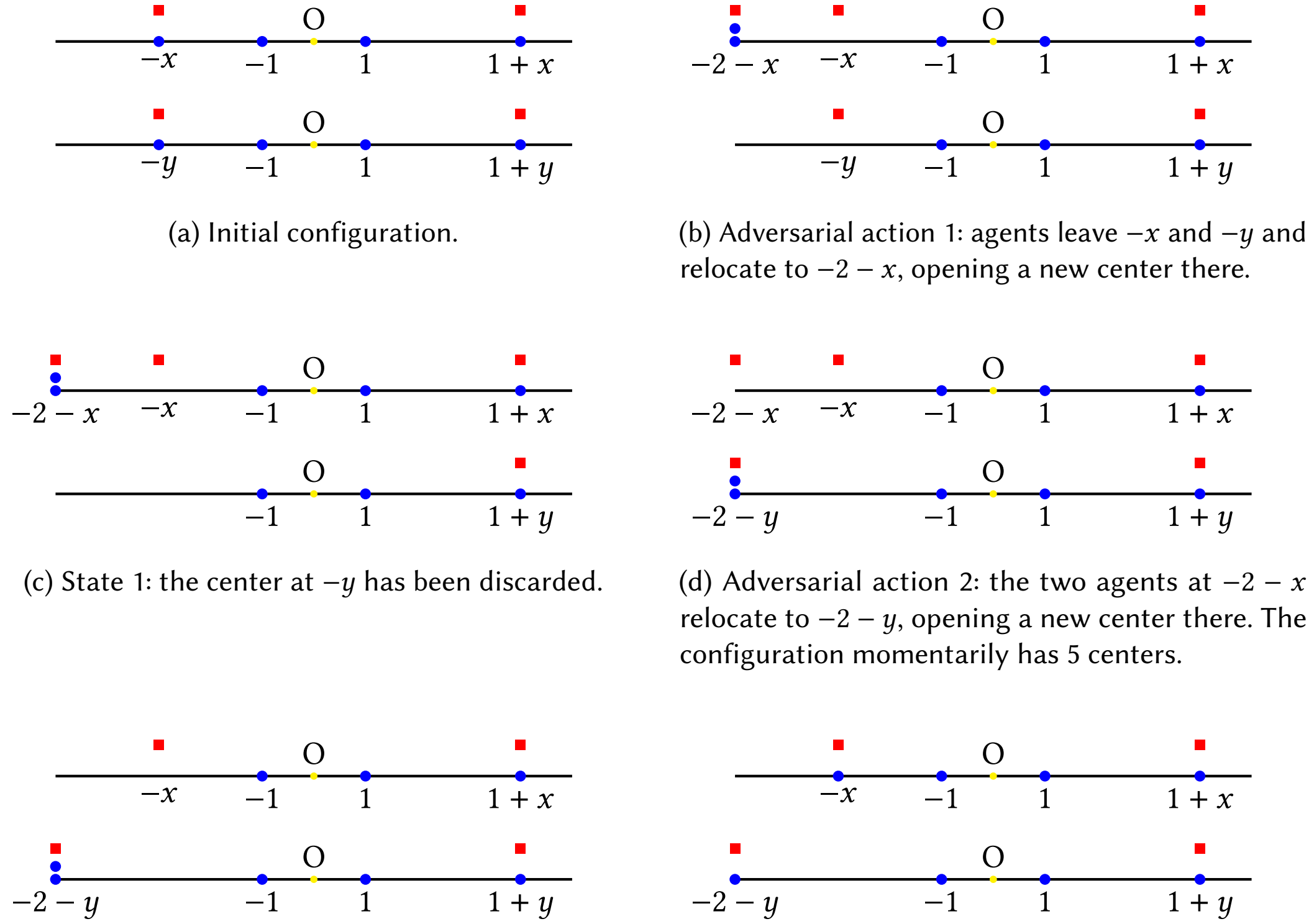

We start by showing the proof for $8$ agents and a set of $4$ centers; at the end, we discuss how
the argument extends to general $n$. The construction of this instance is on a line. Consider two
regions of the line so far from each other that they can be considered two separate lines for our
purpose. Fix origins for each of them, and let $(p,i)$, $i \in \{0,1\}$, denote position $p$ on
line $i$.

Initially, as shown in Figure~\ref{fig:warmup}\subref{fig:initial}, one agent and one center are
placed at each of the locations $(1+x,0)$, $(-x,0)$, $(1+y,1)$, $(-y,1)$; we fix the initial values
of both $x$ and $y$ to $2$. The remaining four agents are placed at $(1,0)$, $(-1,0)$, $(1,1)$,
$(-1,1)$, forming two groups of valid size $2$, one on each line.

Move one agent each from $(-x,0)$ and $(-y,1)$ to $(-(2+x),0)$, as shown in
Figure~\ref{fig:warmup}\subref{fig:A1}. This induces a valid deviating coalition and necessitates
the opening of a cluster center at $(-(2+x),0)$. We now have $5$ centers. The centers at
$(1+x,0)$, $(-(2+x),0)$, $(1+y,1)$ certainly capture (or have support of) at least two agents each.
Thus, by the pigeonhole principle, one of the centers at $(-x,0)$ or $(-y,1)$ has to be discarded.
We distinguish two cases. Suppose first that the center at $(-x,0)$ is closed. The adversary
returns one of the two agents at $(-(2+x),0)$ to $(-y,1)$, which still
hosts a center. Each line then has two centers and, after reflecting
line~0, is in the initial form with $x' = x+1$ and $y' = y$.

Suppose now that the center at $(-y,1)$ is closed (Figure~\ref{fig:warmup}\subref{fig:S1}).

Next, shift the two agents from $(-(2+x),0)$ to $(-(2+y),1)$, which necessitates the opening of a
center at $(-(2+y),1)$ (Figure~\ref{fig:warmup}\subref{fig:A2}). Once again we momentarily have
$5$ centers, and, by the same pigeonhole argument, one of the centers at $(-x,0)$ or $(-(x+2),0)$
must be closed. In the first case, the center at $(-x,0)$ is closed, leaving centers at $(1+x,0)$,
$(-(x+2),0)$, $(1+y,1)$, $(-(y+2),1)$. In the second case
(Figure~\ref{fig:warmup}\subref{fig:S2}), the center at $(-(x+2),0)$ is closed instead, leaving
centers at $(1+x,0)$, $(-x,0)$, $(1+y,1)$, $(-(y+2),1)$. Finally, the adversary returns one of the two agents at $(-(2+y),1)$ to the position that maintained its center, restoring an arrangement isomorphic to the initial configuration.

In either case, we are back to an arrangement similar to the initial one in the sense that on each line there remain exactly two centers,
one at a new extremal distance from the origin and one whose support is determined by the
persisting coalition $\{(1,i),(-1,i)\}$ near the origin. This is enough to repeat the same 
adversarial moves indefinitely. Concretely, in the first case $x' = x+1$, $y' = y+1$, and we have
centers at $(x',0)$, $(-(x'+1),0)$, $(y',1)$, $(-(y'+1),1)$. In the second case, $x' = x$,
$y' = y+1$, and we have centers at $(x'+1,0)$, $(-x',0)$, $(y',1)$, $(-(y'+1),1)$.

Define a potential $\Phi$, the sum of the distances from the origin to the nearest center on
line $0$ and on line $1$. In every case, $\Phi = x' + y' \geq x + y + 1$. The adversary repeats the
replacement strategy above indefinitely to enforce an ever-increasing $\Phi$. At every point, at
least one of $x$ or $y$ is at least $\Phi/2$. Hence, on one of the two lines $i$, the nearest center
is at distance at least $\Phi/2$ from the origin, and since the agents at $(1,i)$, $(-1,i)$ form a
group of valid size, the claim follows.

The construction above extends to general (even) $n$ with $k = n/2$. In addition to the $8$
agents on the two lines, place $n/2 - 4$ further pairs of co-located agents, each pair at its own
location, mutually far apart and far from the two original lines. Since $h = \lceil n/k \rceil = 2$
(unchanged from the base case), each such isolated pair 
must be served by a dedicated center, consuming $n/2 - 4$ centers. Since $k = n/2$
in total, exactly $4$ centers remain for the two original lines, and the adversarial strategy
described above applies verbatim to these $4$ centers, forcing the same unbounded growth of the
potential $\Phi$.

\end{proof}

\subsection*{Proof of~\Cref{thm:natural-insertions-LSC}}

\begin{proof}

Fix \(k\ge 8\) and let \(m=\lfloor k/4\rfloor\). We construct an insertion
sequence on the real line for which the approximation factor exceeds \(m\).
Let
\[
  z_j=(-1)^j(j+2)\quad (0\le j\le k-2),
  \qquad p_j=10k+j\quad (0\le j\le m).
\]
The feasible centers are the origin, the \(z_j\)'s, and the \(p_j\)'s.
Initially, select all \(k-1\) centers \(z_j\) and the center \(p_0\).
Place \(m+1\) agents at \(+1\), \(m\) agents at \(-1\), and all remaining
agents at \(p_0\), for a total of \(k(m+1)\) agents. The initial threshold
is \(m+1\). This solution is PF: among the unselected locations, only the
origin is strictly preferred by any agent, and only the \(m\) agents at
\(-1\) strictly prefer it. This initialization is also obtainable by
GreedyCapture with tie-breaking: \(p_0\) opens at radius zero, and \(z_0=2\)
can open at radius one, tied with the origin. Only \(m\) agents then remain,
and we complete the solution with the other \(z_j\)'s.

We give \(m\) phases of \(k\) individual insertions each. In phase \(t\),
where \(1\le t\le m\), the threshold after every insertion is
\(h_t=m+t+1\). We show inductively that the update in phase \(t\) can
replace \(z_{t-1}\) by \(p_t\). Thus at its start the selected centers are  $z_{t-1},z_t,\ldots,z_{k-2}$
and $p_0,p_1,\ldots,p_{t-1}$.
First insert two agents at \(z_t\), one at each of \(p_1,\ldots,p_{t-1}\),
and \(k-2-(t-1)-h_t\) agents at \(p_0\). The last quantity is nonnegative
since \(k\ge4m\) and \(m\ge2\). All these insertions are at selected
centers. Finally, insert \(h_t\) agents, one at a time, at \(p_t\).
Before the last insertion, the agents at \(p_t\) are fewer than \(h_t\).
Their nearest center is at distance one, so the only feasible location
they strictly prefer is \(p_t\). No other agent strictly prefers \(p_t\).
Thus these insertions create no new blocking coalition before the last one.
The last insertion forces \(p_t\) to open, since \(h_t\) agents are now
co-located there. If the algorithm ever violates \(m\)-PF earlier, the
desired lower bound already holds.

Consider the temporary set of \(k+1\) candidates after adding \(p_t\).
Call the agents at \(\pm1\) or at one of the \(z_j\)'s local.
On the side of the origin containing \(z_t\) there are exactly \(h_t\)
local agents, and on the opposite side there are exactly \(h_t-1\).
Indeed, initially the positive side has one more agent, and in each phase
two agents are added to the side of \(z_t\), alternating sides starting
with the negative side. All local agents lie between \(z_{t-1}\) and
\(z_t\), inclusive.

\emph{LSC.}
The midpoint of \(z_{t-1}\) and \(z_t\) is at \(+1/2\) or \(-1/2\).
Thus each local agent is closest to the nearer endpoint on its own side.
In particular, \(z_{t-1}\) has support \(h_t-1\).
At this update the population is \(kh_t\), so LSC may discard \(z_{t-1}\).

\emph{Non-truncated GCCC.}
Every \(p_j\), \(0\le j\le t\), has at least \(h_t\) co-located agents,
so all these centers open at radius zero. Only local agents remain.
The ball at \(z_t\) reaches all \(h_t\) agents on its side at radius
\(\lvert z_t\rvert-1=t+1\). No other local candidate reaches the threshold
by this radius. A candidate on the opposite side has only \(h_t-1\)
agents on its side and is at distance at least \(t+2\) from the closest
agent across the origin. A candidate farther out on the side of \(z_t\)
has reached neither the agents at distance one from the origin on that
side nor any agent on the opposite side. Consequently \(z_t\) opens at
radius \(t+1\). Exactly \(h_t-1\) agents remain, so GreedyCapture stops.
In particular \(z_{t-1}\) has not opened. We may complete the output to
\(k\) centers by retaining every remaining candidate except \(z_{t-1}\).
This proves the induction for both rules.

At the end of phase \(m\), the threshold is \(2m+1\), exactly the size of
the coalition at \(\{-1,+1\}\). Each member is at distance one from the
feasible center \(0\). Every selected center is at distance at least
\(m+2\) from the origin, so each coalition member is at distance at least
\(m+1\) from its nearest selected center. Hence the solution violates
\(m\)-PF. Since \(m=\lfloor k/4\rfloor\), the lower bound follows.
\end{proof}

\section{\GrC Pseudocode}\label{app:GC}

\begin{algorithm}[h]

  \SetAlgoNoLine
  \KwIn{agents $N$,  group size $h$}
  \KwOut{ A collection of  groups $\G$}
    $\delta\gets 0$\;
    $\G\gets \emptyset$\;
    $N'\gets N$\;
    \While{$|N'|\geq h$}{
    Smoothly increase $\delta$\;
         $C_G\gets \cup_{G\in \G}  \gc(G)$\;
    
        \For{$c\in C_G$}{
         
            \If{$|B(c,\delta)\cap N'|\ge 1$}{
            $N'\gets N'\setminus B(c,\delta)$\;
            }
        }

        \For{$\text{$c\in M\setminus C_G$}$}{
            \If{$|B(c,\delta)\cap N'|\ge h$}{
            $N'\gets N'\setminus B(c,\delta)$\;
            $G\gets B(c,\delta) $\;
            $\gc(G)\gets c$\;
            $\G\gets \G \cup  G;$
            }
        }
    
    }

  \caption{\GrC}
  \label{alg:GrC}
\end{algorithm}

\end{document}